\pdfoutput=1
\documentclass[aps,pra,amsmath,amssymb,amsfonts,twocolumn]{revtex4-2}
\usepackage[T1]{fontenc}
\usepackage{hyperref}
\usepackage{times}
\usepackage{graphicx}
\usepackage{dcolumn}
\usepackage{bm}
\usepackage{bbold}
\newcolumntype{d}[1]{D{.}{.}{#1}}
\newcommand\Tstrut{\rule{0pt}{2.6ex}}
\newcommand\Bstrut{\rule[-0.9ex]{0pt}{0pt}}
\usepackage{tikz}
\newcommand{\ft}{\tilde f}
\newcommand{\vO}{\vec{\mathcal O}}
\makeatletter\newcommand\noalignshift{\def\x@calc@shift@rc{\saveshift@0}}\makeatother % keeps amsmath from re-centring an align on its numbered line
\tikzset{
  mi/.style  = {line cap=round, line join=round},
  ml/.style  = {line width=0.5pt},   % massless
  mv/.style  = {line width=1.7pt},   % massive
}

\newcommand{\MIcell}[2]{%
  \begin{tikzpicture}[mi]
    \useasboundingbox (-1.05,-0.62) rectangle (1.05,0.98);
    \node[anchor=north west, inner sep=0pt] at (-1.05,0.98) {#1};
    #2
  \end{tikzpicture}}

\newcommand{\miPetal}[2]{%
  \draw[#1] (0,0) .. controls +(#2-45:0.95) and +(#2+45:0.95) .. (0,0);}
\newcommand{\miTadL}[2]{\draw[#1] (#2-0.25,0) circle[radius=0.25];}
\newcommand{\miTadR}[2]{\draw[#1] (#2+0.25,0) circle[radius=0.25];}

\newcommand{\miSun}[3]{%
  \draw[#1] (0.5,0) arc[start angle=0, end angle=180, radius=0.5];
  \draw[#3] (-0.5,0) arc[start angle=180, end angle=360, radius=0.5];
  \draw[#2] (-0.5,0) -- (0.5,0);}

\newcommand{\miBas}[2]{%
  \draw[#1] (0.5,0) arc[start angle=0, end angle=180, radius=0.5];
  \draw[#2] (-0.5,0) arc[start angle=180, end angle=360, radius=0.5];
  \draw[ml] (-0.5,0) to[bend left=32]  (0.5,0);
  \draw[ml] (-0.5,0) to[bend right=32] (0.5,0);}

\newcommand{\miG}[1]{%
  \draw[ml] (60:0.5)  arc[start angle=60,  end angle=180, radius=0.5];
  \draw[ml] (180:0.5) arc[start angle=180, end angle=300, radius=0.5];
  \draw[#1] (-60:0.5) arc[start angle=-60, end angle=60,  radius=0.5];
  \draw[ml] (180:0.5) to[bend right=30] (60:0.5);
  \draw[ml] (180:0.5) to[bend left=30]  (-60:0.5);}

\newcommand{\miBan}[2]{%
  \draw[#1] (0.5,0) arc[start angle=0, end angle=180, radius=0.5];
  \draw[#2] (-0.5,0) arc[start angle=180, end angle=360, radius=0.5];
  \draw[ml] (-0.5,0) to[bend left=48]  (0.5,0);
  \draw[ml] (-0.5,0) -- (0.5,0);
  \draw[ml] (-0.5,0) to[bend right=48] (0.5,0);}

\newcommand{\miGG}[2]{%
  \draw[#1] (210:0.5) arc[start angle=210, end angle=330, radius=0.5];
  \draw[ml] (-30:0.5) arc[start angle=-30, end angle=90,  radius=0.5];
  \draw[#2] (90:0.5)  arc[start angle=90,  end angle=210, radius=0.5];
  \draw[ml] (-30:0.5) to[bend left=30]  (90:0.5);
  \draw[ml] (90:0.5)  to[bend right=14] (210:0.5);
  \draw[ml] (90:0.5)  to[bend left=30]  (210:0.5);}

\newcommand{\miJ}{\draw[mv] (0,0) circle[radius=0.5];}
\newcommand{\miJJ}{\miPetal{mv}{0}\miPetal{mv}{180}}
\newcommand{\miKone}{\miSun{mv}{ml}{ml}}
\newcommand{\miJJJ}{\miPetal{mv}{90}\miPetal{mv}{210}\miPetal{mv}{330}}
\newcommand{\miJK}{\begin{scope}[xshift=2.5mm]\miSun{mv}{ml}{ml}\miTadL{mv}{-0.5}\end{scope}}
\newcommand{\miIone}{\miBas{mv}{ml}}
\newcommand{\miItwo}{\miBas{mv}{mv}}
\newcommand{\miGone}{\miG{mv}}
\newcommand{\miJJJJ}{\miPetal{mv}{45}\miPetal{mv}{135}\miPetal{mv}{225}\miPetal{mv}{315}}
\newcommand{\miJJK}{\miSun{mv}{ml}{ml}\miTadL{mv}{-0.5}\miTadR{mv}{0.5}}
\newcommand{\miKK}{\begin{scope}[xshift=-5mm]\miSun{mv}{ml}{ml}\end{scope}\begin{scope}[xshift=5mm]\miSun{mv}{ml}{ml}\end{scope}}
\newcommand{\miJIone}{\begin{scope}[xshift=2.5mm]\miBas{mv}{ml}\miTadL{mv}{-0.5}\end{scope}}
\newcommand{\miJItwo}{\begin{scope}[xshift=2.5mm]\miBas{mv}{mv}\miTadL{mv}{-0.5}\end{scope}}

\newcommand{\miBBone}{\miBan{mv}{ml}}
\newcommand{\miBBtwo}{\miBan{mv}{mv}}
\newcommand{\miGGone}{\miGG{mv}{ml}}
\newcommand{\miGGtwo}{\miGG{mv}{mv}}

\allowdisplaybreaks

\begin{document}

\title{Large-photon-energy asymptotics of the Bethe logarithm for arbitrary Coulomb systems}

\author{Micha\l~Si{\l}kowski}
\email[]{silkowski@umk.pl}
\affiliation{Institute of Physics, Faculty of Physics, Astronomy and Informatics, Nicolaus Copernicus University in Toru\'n, Grudzi\k{a}dzka 5, 87-100 Toru\'n, Poland}
\affiliation{Faculty of Chemistry, Adam Mickiewicz University in Pozna\'n, Uniwersytetu Pozna\'nskiego 8, 61-614 Pozna\'n, Poland}

\date{\today}

\begin{abstract}
The Bethe logarithm, the key quantity of the leading quantum-electrodynamic correction to bound-state energies, is evaluated most accurately as an integral over the virtual-photon energy $k$,
with the high-energy tail of the integrand represented by its large-$k$ asymptotic expansion. For correlated few-body systems, this expansion has been known analytically up to the order $k^{-3}$
for arbitrary masses and up to $k^{-7/2}$ for fixed nuclei, and the higher-order terms have to be fitted, which limits the attainable accuracy in precision studies of light atoms and molecules.
Using the method of regions in dimensional regularization together with modern multiloop techniques, we derive this expansion through order $k^{-9/2}$ for nonrelativistic Coulomb systems
with arbitrary particle masses and charges. We extend the $k^{-7/2}$ coefficient to arbitrary masses and obtain the $k^{-4}\ln k$ and $k^{-4}$ coefficients analytically.
At order $k^{-9/2}$, two relative momenta can become large simultaneously, which gives a contribution proportional to the contact density of three particles.
With one universal constant in the two-particle contribution fixed by matching to the hydrogen \(1S\) state, the resulting coefficients agree with the exact expansions for all hydrogenic states.
\end{abstract}
\maketitle

% =====================================================================================================
\section{Introduction}
% =====================================================================================================
The leading quantum-electrodynamic (QED) correction of order $\alpha^3$ to the energy levels of atoms and
molecules~\cite{Bethe1947,BetheSalpeter1957,Eides2001,JentschuraAdkins2022} has a simple form. For a system of particles with masses $m_a$
and charges $e_a$, nuclei included, its spin-independent coefficient of $\alpha^3$ reads, in atomic units~\cite{BetheSalpeter1957,Puchalski2019iso},
\begin{align}
      E_{\mathrm{QED}}\! ={}& \!-\frac{2}{3\pi}{\cal D}\ln k_0
\!+\!\sum_{a<b}\bigl[
c_{ab}\langle\delta^3(r_{ab})\rangle
\!+\!d_{ab}\langle r_{ab}^{-3}\rangle\bigr],
\label{E5}
\end{align}
where the Bethe logarithm $\ln k_0$ and ${\cal D}=\langle\vec J\,(H-E)\,\vec J\rangle$, with the electric current $\vec J$ of all particles, are defined
in Eq.~(\ref{lnk0}) below, and $\langle r_{ab}^{-3}\rangle$ is the regularized expectation value of the Araki--Sucher operator.
The coefficients $c_{ab}$ and $d_{ab}$ depend on the masses and charges of the particle pair, and $c_{ab}$ also contains $\ln\alpha$.
Accurate methods for the expectation values of the Dirac $\delta$ functions and of the Araki--Sucher operator are by now well established,
also for explicitly correlated Gaussian functions, which do not satisfy the cusp conditions~\cite{Puchalski2019,Silkowski2023,Balcerzak2017,Racsai2024}.
By far the most complicated part remains the Bethe logarithm, which is part of the low-energy contribution to the self-energy.
It is a logarithmic mean excitation energy, defined by a sum over the complete spectrum of the nonrelativistic Hamiltonian,
in which the continuum typically dominates. Present-day precision physics of bound-state QED in
atoms and molecules~\cite{Holsch2019,Puchalski2019,Alighanbari2020,Patra2020,Patkos2021}, including those involving exotic and antimatter
particles~\cite{Hori2016,Korobov2014,KorobovHilicoKarr2014,Adkins2022,DrakeGoldman1999}, relies on its accurate values.
For the determination of fundamental constants from the spectroscopy of H$_2^+$ and HD$^+$, the reduction of its numerical uncertainty
has been identified as the priority of theoretical efforts~\cite{Karr2025}. In the nonadiabatic calculations of H$_2$ and its isotopologues,
the final uncertainty of $\ln k_0$ comes from the contribution of large virtual-photon energies, which is extrapolated rather than computed~\cite{Puchalski2019,Puchalski2019iso}.

A direct summation over a discretized spectrum converges slowly and requires pseudostates spanning many orders of magnitude
in energy~\cite{DrakeSwainson1990,DrakeGoldman1999,Yan2003}.
An alternative approach, introduced by Schwartz~\cite{Schwartz1961}, is to write $\ln k_0$ as an integral over the energy $k$ of the
virtual photon. The integrand, a matrix element of the resolvent $(H-E+k)^{-1}$, is evaluated in a finite basis
for $k$ below a cutoff $K$, while for $k>K$ it is replaced by its asymptotic expansion for large $k$.
This approach was developed further by Forrey and Hill~\cite{ForreyHill1993}, by Bukowski {\it et al.}~\cite{Bukowski1992,BukowskiJeziorski1992},
whose trial functions represent analytically the singular behavior of the first-order wave function at large $k$,
and by Korobov~\cite{Korobov1999,Korobov2004,Korobov2012,KorobovZhong2012,Korobov2019}, who obtained the most precise values
for helium and the hydrogen molecular ions. Pachucki and Komasa formulated it in terms of the variable $t=1/\sqrt{1+2k}$
for explicitly correlated bases in lithium and beryllium~\cite{PachuckiKomasa2003,PachuckiKomasa2004}, and integral representations of this kind have also been used for
H$_2$~\cite{Piszczatowski2009,Puchalski2019,Puchalski2019iso,Silkowski2023} and HeH$^+$~\cite{Silkowski2026}, as well as for other molecules~\cite{FerencMatyus2023} and many-electron atoms~\cite{Lesiuk2020,LesiukLang2023}.
In all these approaches the basis set has to describe the first-order wave function at large $k$, which near each
coalescence point decays as $e^{-\sqrt{2\mu k}\,r}$ on the short length scale $(2\mu k)^{-1/2}$, where $\mu$ is the
reduced mass of the coalescing pair.

The accuracy of the Schwartz-type evaluation is limited by the knowledge of the asymptotic expansion. The terms omitted from
the expansion determine the error of the high-energy part of the integral, which decreases only as a low inverse power of $K$
and can be reduced by increasing $K$ only at the expense of much larger basis sets~\cite{KorobovZhong2012,SalmanKarr2026}. The terms up to $k^{-3}$,
with the powers of $1/k$ counted in $\langle\vec J\,(H-E+k)^{-1}\vec J\rangle$ as in Sec.~\ref{sec:bethelog},
are known for an arbitrary few-body system~\cite{Schwartz1961,ForreyHill1993,Korobov2012,Korobov2012err}, and their dependence on the reduced masses
has been found to be important, since its neglect caused a systematic shift of earlier results for H$_2^+$ and HD$^+$~\cite{Korobov2012}.
Recently, Yang {\it et al.}~\cite{Yang2025} derived the leading terms of the expansion from the forward-scattering amplitudes
with two and three photon exchanges in dimensional regularization and used them to accelerate the convergence of $\ln k_0$.
The next coefficient, of the order $k^{-7/2}$, was derived by Forrey and Hill~\cite{ForreyHill1993} for electrons in the field of infinitely heavy nuclei,
whereas higher-order terms have been determined thus far only by fitting to the numerical integrand.
In practice, all terms beyond $k^{-3}$ are fitted in almost all calculations beyond the hydrogenic case, for example in the H$_2$
calculations mentioned above~\cite{Puchalski2019,Puchalski2019iso} and in the recent calculation of the photodetachment energy of H$^-$~\cite{SalmanKarr2026}.

In this work we derive the large-$k$ expansion of the Bethe-logarithm integrand for a nonrelativistic Coulomb
system with arbitrary masses and charges of the particles, including the complete terms of the order $k^{-7/2}$, $k^{-4}\ln k$, and $k^{-4}$,
as well as the term of the order $k^{-9/2}$.
We use the method of regions~\cite{BenekeSmirnov1998,Smirnov2002}, in which the integrand is decomposed into contributions from two
momentum scales, the soft scale of atomic momenta and the hard scale $p\sim\sqrt{2\mu k}$ of the relative momentum of a single coalescing pair.
The soft contribution is a series of expectation values of operators that are singular at the coalescence points, and the hard
contribution for a single pair is given by vacuum Feynman integrals with a single mass scale. Both are regularized dimensionally,
as in the nonrelativistic QED calculations of higher-order corrections~\cite{Pachucki2006}, and the divergences cancel in their sum,
leaving the results in regulator-free form.

The coefficient of $k^{-7/2}$ requires three-loop integrals and that of $k^{-4}$ four-loop integrals. We reduce them
with integration-by-parts identities~\cite{Tkachov1981,ChetyrkinTkachov1981,LiteRed2012,LiteRed2014} to master integrals~\cite{SM}, which we evaluate in closed form and, where available, compare with Ref.~\cite{SchroderVuorinen2005}.
At the order $k^{-9/2}$, two pairs that share a particle, such as $(a,b)$ and $(a,c)$, can be hard simultaneously.
This double-hard region of three coalescing particles gives one-loop integrals with the two mass scales $\sqrt{2\mu_{ab}k}$ and $\sqrt{2\mu_{ac}k}$.
At the same order, the five-loop hard-scale term, which we do not evaluate, contributes one universal constant multiplying the pair contact density.
The exact hydrogen $1S$ expansion is used to fix it, and the excited hydrogen states then provide independent tests of the terms that survive for an isolated particle pair.

The paper is organized as follows. Section~\ref{sec:bethelog} defines the integrand and gives the coefficients for arbitrary masses and charges and in the Born--Oppenheimer limit.
Section~\ref{sec:method} introduces the method of regions and the power counting used in Sec.~\ref{sec:derivation} to derive the coefficients.
Section~\ref{sec:hydrogen} compares the coefficients with the exact hydrogenic expansion for $S$, $P$, and $D$ states.
Section~\ref{sec:discussion} discusses previous work and the utility of the coefficients in few-body calculations. Technical details are collected in the appendices.
We use atomic units, $\hbar=e=m_e=4\pi\varepsilon_0=1$, throughout, so that masses, charges, lengths, and energies, including the photon energy $k$,
are in units of $m_e$, $e$, the Bohr radius, and the Hartree energy, and logarithms such as $\ln k$, $\ln\mu_{ab}$, and $\ln r_0$ refer to these units.
The symbol $\equiv$ denotes a definition.

% =====================================================================================================
\section{Bethe logarithm and its large-photon-energy expansion}\label{sec:bethelog}
% =====================================================================================================
\subsection{Integral representation}
We consider a system of particles with masses $m_a$ and charges $e_a$, described by the nonrelativistic Hamiltonian with Coulomb interactions
\begin{align}
	H &= \sum_a \frac{p_a^2}{2m_a} + V, \qquad V = \sum_{a<b} V_{ab}, \nonumber\\
	V_{ab} &= \frac{e_ae_b}{r_{ab}}, \qquad \vec r_{ab} = \vec r_a - \vec r_b,
\end{align}
and its eigenstate $\Psi$ with energy $E$ and total momentum zero, $(H-E)\Psi=0$ and $\sum_a\vec p_a\Psi=0$.
Expectation values are taken in this state, $\langle X\rangle\equiv\langle\Psi|X|\Psi\rangle$ with $\langle\Psi|\Psi\rangle=1$. The Bethe logarithm is
\begin{align}
	\ln k_0 &= \frac{\big\langle \vec J\,(H-E)\,\ln\big|2(H-E)\big|\,\vec J\big\rangle}{\cal D}, \nonumber\\
	{\cal D} &\equiv \big\langle \vec J\,(H-E)\,\vec J\big\rangle \nonumber\\
	&= -2\pi\sum_{a<b} e_ae_b\Big(\frac{e_a}{m_a}-\frac{e_b}{m_b}\Big)^2\big\langle\delta^3(r_{ab})\big\rangle,
	\label{lnk0}
\end{align}
where $\vec J = \sum_a e_a\,\vec p_a/m_a$ is the electric current operator, and the factor of 2 in the argument of the logarithm
expresses $k_0$ in units of the Rydberg energy. The ratio is defined for ${\cal D}\neq0$. For states with ${\cal D}=0$, such as the hydrogenic states
with $l>0$, only its numerator, the integral in Eq.~(\ref{lnk0int}) below, is defined, and the Bethe logarithm
has to be normalized differently~\cite{JentschuraMohr2005}.
Using the identity $a\ln|2a| = \int_0^\infty {\rm d}k\,\big[a/(k+\tfrac12) - a/(a+k)\big]$, one can write $\ln k_0$ as an integral over the photon energy,
\begin{align}
	{\cal D}\,\ln k_0 &= \int_0^\infty {\rm d}k\,\bigg[f(k) - \langle\vec J^2\rangle + \frac{\cal D}{k+\frac12}\bigg], \nonumber\\
	f(k) &\equiv \bigg\langle \vec J\,\frac{k}{H-E+k}\,\vec J\bigg\rangle.
	\label{lnk0int}
\end{align}
The function $f(k)$ and the coefficients of its expansion are defined for all states.
For excited states with lower-lying levels $\Psi_m$, $E_m<E$, the absolute value in Eq.~(\ref{lnk0}) defines $\ln k_0$ by the real part
of the self-energy~\cite{JentschuraAdkins2022}. The function $f(k)$ then has a pole at $k=E-E_m$ for each lower-lying level with $\langle\Psi_m|\vec J|\Psi\rangle\neq0$, and the integral is understood as a principal value.
Equivalently, as in Ref.~\cite{ForreyHill1993}, the terms of the lower-lying levels, $|\langle\Psi_m|\vec J|\Psi\rangle|^2(E_m-E)\ln|2(E_m-E)|$,
can be summed explicitly, and Eq.~(\ref{lnk0int}) applied to the remaining states has no poles. Since these levels contribute to $f(k)$ only
integer powers of $1/k$, the coefficients of the half-integer powers and of $\ln k$ are the same with and without them (see Appendix~\ref{sec:FH}).

\subsection{Asymptotic expansion}
Following Korobov~\cite{Korobov2012}, we label the coefficients of the large-$k$ expansion of $f(k)$ by the power of $1/k$
in $f(k)/k = \langle\vec J\,(H-E+k)^{-1}\vec J\rangle$,
\begin{align}
	f(k) ={}& f_1 + \frac{f_2}{k} + \frac{f_{5/2}}{k^{3/2}} + \frac{f_{3l}\ln k + f_3}{k^2} \nonumber\\
	&+ \frac{f_{7/2}}{k^{5/2}} + \frac{f_{4l}\ln k + f_4}{k^3} + \frac{f_{9/2}}{k^{7/2}} + O\big(k^{-4}\ln k\big).
	\label{fkexp}
\end{align}
This form of the remainder, with a single power of $\ln k$, holds when only pairs of particles coalesce, as for two particles or
one-electron molecules in the Born--Oppenheimer (BO) approximation. In general, the remainder is expected to contain higher powers of $\ln k$ (Sec.~\ref{sec:discussion}).
The coefficients $C_1,\ldots,C_4$ of Forrey and Hill~\cite{ForreyHill1993} are labeled differently, and their
relation to ours is given in Appendix~\ref{sec:FH}.
Inserting the identity
\begingroup\medmuskip=2mu\thickmuskip=3mu
\begin{align}
	\frac{1}{H-E+k} = \frac{1}{k} - \frac{H-E}{k^2} + \frac{H-E}{k}\frac{1}{H-E+k}\frac{H-E}{k}
	\label{fkres}
\end{align}
\endgroup
into $f(k)$ and using $(H-E)\vec J\Psi = -i\,\vO\Psi$, we obtain
\begin{align}
	f(k) &= \langle\vec J^{\,2}\rangle - \frac{\cal D}{k} + \frac{\ft(k)}{k}, \nonumber\\
	\ft(k) &\equiv \bigg\langle \vO\,\frac{1}{H-E+k}\,\vO\bigg\rangle,
	\label{ftilde}
\end{align}
so that $f_1 = \langle\vec J^{\,2}\rangle$ and $f_2=-{\cal D}$, where
\begin{align}
	\vO &\equiv [H,i\vec J] = -\sum_a\frac{e_a}{m_a}\,\vec\nabla_a V = \sum_{a<b} \vO_{ab}, \nonumber\\
	\vO_{ab} &\equiv \beta_{ab}\,\frac{\vec r_{ab}}{r_{ab}^3}, \qquad \beta_{ab} \equiv e_ae_b\Big(\frac{e_a}{m_a}-\frac{e_b}{m_b}\Big).
	\label{r3}
\end{align}
The coupling $\beta_{ab}$ depends on the masses and charges of the particles. It reduces to a nuclear charge only in the
BO limit, where $\beta_{aX}=Z_X$ for an electron $a$ and an infinitely heavy nucleus $X$ [see Eqs.~(\ref{res72BO})--(\ref{res92BO})].
Pairs of particles with equal charge-to-mass ratios, such as two electrons, have $\beta_{ab}=0$ and do not contribute to $\vO$.
All remaining coefficients follow from the expansion of the remainder, $\ft(k)$,
\begin{align}
	\ft(k) ={}& \frac{f_{5/2}}{k^{1/2}} + \frac{f_{3l}\ln k + f_3}{k} + \frac{f_{7/2}}{k^{3/2}} \nonumber\\
	&+ \frac{f_{4l}\ln k + f_4}{k^2} + \frac{f_{9/2}}{k^{5/2}} + O\big(k^{-3}\ln k\big).
	\label{ftexp}
\end{align}
The corresponding expansion in the variable $t=1/\sqrt{1+2k}$, which compactifies the integration domain, as in
Refs.~\cite{PachuckiKomasa2003,PachuckiKomasa2004,Silkowski2023}, is given in Appendix~\ref{sec:texp}.
If the expansion is used for $k>K$, the first unknown term contributes to Eq.~(\ref{lnk0int}) at the order $K^{-3/2}$ when the
coefficients up to $f_3$ are known, at the order $K^{-5/2}$ when $f_{7/2}$, $f_{4l}$, and $f_4$ are known as well, and at the order
$K^{-3}$, up to logarithms, when also $f_{9/2}$ is known.

\subsection{Coefficients for arbitrary masses and charges}\label{sec:coeffs}
For each pair $(a,b)$ we denote by $\mu_{ab}=m_am_b/(m_a+m_b)$ its reduced mass and by $\vec p_{ab}$ the relative momentum conjugate to $\vec r_{ab}$,
and we define
\begin{align}
	W_{ab} \equiv H - \frac{p_{ab}^2}{2\mu_{ab}} - V_{ab} - E
	\label{Wdef}
\end{align}
as the part of $H-E$ that is regular at an isolated coalescence of $a$ and $b$. It contains the kinetic energy of the center of mass of the pair and of the other
particles, together with all other interactions. At $\vec r_{ab}=0$, where it enters the matrix elements below, $W_{ab}$ acts on the coordinates
other than $\vec r_{ab}$ as the Hamiltonian of the system with the pair replaced by a single particle of mass $m_a+m_b$ and charge $e_a+e_b$, minus $E$.
All matrix elements in Eqs.~(\ref{res52})--(\ref{res92BO}) are three-dimensional and contain no dimensional regulator. Those of $1/r_{ab}^4$ and $1/r_{ab}^6$
are in general divergent and are defined in Eqs.~(\ref{r4def}) and (\ref{r6def}) below. The second term of Eq.~(\ref{res4}) and the products with two different nuclei
in Eq.~(\ref{res4BO}) converge only conditionally, with the order of integration stated below them, and all other matrix elements converge absolutely. Apart from the three-particle contacts, the contact matrix elements remain finite at the coalescence
of three particles, where their integrands grow at most as the inverse square of the distance between the third particle and the pair.

Derivatives are taken with respect to $\vec r_{ab}$ at a fixed center of mass of the pair, $\vec\nabla\equiv\mu_{ab}\,(\vec\nabla_a/m_a-\vec\nabla_b/m_b)$.
Besides $\Psi$, they act on $W_{ab}$, that is, on $V-V_{ab}$, and on the contribution of the other pairs to $\vO$, $\vO'\equiv\vO-\vO_{ab}$.
With $\psi_0\equiv\Psi|_{\vec r_{ab}=0}$, which depends on the coordinates other than $\vec r_{ab}$, the contact terms are
$\langle4\pi\delta^3(r_{ab})\,X\rangle\equiv4\pi\big\langle\psi_0\big|\,X|_{\vec r_{ab}=0}\big|\psi_0\big\rangle$ for $X=1$, $W_{ab}$, $\nabla^2W_{ab}$, and $\vec\nabla\cdot\vO'$,
and $\langle4\pi\delta^3(r_{ab})\,W_{ab}^2\rangle\equiv4\pi\,\big\|\,W_{ab}|_{\vec r_{ab}=0}\,\psi_0\big\|^2$. Because of the cusp, the derivatives of $\Psi$ at $\vec r_{ab}=0$
depend on the direction $\hat n$ of approach, and in matrix elements with derivatives of $\Psi$ we average each derivative over $\hat n$ before forming the products,
\begin{align}
	\nabla^i\Psi\big|_{\vec r_{ab}=0^+\hat n} &= \psi_1^i+\mu_{ab} e_ae_b\,\psi_0\,\hat n^i, \nonumber\\
	\big\langle\vec p_{ab}\,4\pi\delta^3(r_{ab})\,X\,\vec p_{ab}\big\rangle &\equiv 4\pi\big\langle\psi_1^i\big|\,X|_{\vec r_{ab}=0}\big|\psi_1^i\big\rangle, \nonumber\\
	{\rm Re}\big\langle\vec\nabla\Psi\big|\,4\pi\delta^3(r_{ab})\,(\vec\nabla W_{ab})\big|\Psi\big\rangle &\equiv 4\pi\,{\rm Re}\big\langle\psi_1^i\big|\,\nabla^iW_{ab}\big|\psi_0\big\rangle, \nonumber\\
	\big\langle p_{ab}^ip_{ab}^j\,4\pi\delta^3(r_{ab})\,p_{ab}^ip_{ab}^j\big\rangle_D &\equiv 16\pi\,\big\langle\psi_2^{ij}\big|\psi_2^{ij}\big\rangle, \label{gradME}
\end{align}
for $X=1$ and $W_{ab}$, where $\psi_1^i$ is the direction average of the gradient and $\psi_2^{ij}$, the traceless part of the coefficient of $r_{ab}^ir_{ab}^j$
in the expansion of $\Psi$ around $\vec r_{ab}=0$, equals half the direction average of the traceless second derivatives
(see Appendix~\ref{sec:cusp3} for other conventions and for $\Psi$ in interparticle distances).
In the third line, the gradient $\vec\nabla W_{ab}|_{\vec r_{ab}=0}=-\mu_{ab}{(e_a/m_a-e_b/m_b)}\sum_{c\neq a,b}e_c\,\vec r_{ac}/r_{ac}^3$ is proportional to the electric field of the other particles at the pair.
For hydrogenic $S$ states, $\psi_1^i=\psi_2^{ij}=0$, so the derivative contact matrix elements in Eq.~(\ref{gradME}) vanish. The singular operators $1/r_{ab}^4$ and $1/r_{ab}^6$ are defined with a cutoff $r_0$
at small $r_{ab}$ and the divergent terms subtracted,
\begin{align}
	&\biggl\langle\frac{1}{r_{ab}^4}\biggr\rangle \equiv \lim_{r_0\to0}\bigg\{\biggl\langle\frac{\theta(r_{ab}-r_0)}{r_{ab}^4}\biggr\rangle \nonumber\\*
	&\quad- \big\langle 4\pi\delta^3(r_{ab})\big\rangle\Big[\frac{1}{r_0} - 2\mu_{ab} e_ae_b\,(\ln r_0+\gamma_E)\Big]\bigg\}, \label{r4def}\\
	&\biggl\langle\frac{1}{r_{ab}^6}\biggr\rangle \equiv \lim_{r_0\to0}\bigg\{\biggl\langle\frac{\theta(r_{ab}-r_0)}{r_{ab}^6}\biggr\rangle \nonumber\\*
	&\quad- \big\langle 4\pi\delta^3(r_{ab})\big\rangle\Big[\frac{1}{3r_0^3} + \frac{\mu_{ab} e_ae_b}{r_0^2} + \frac{5\mu_{ab}^2(e_ae_b)^2}{3r_0} \nonumber\\
	&\quad\qquad - \frac79\,\mu_{ab}^3(e_ae_b)^3(\ln r_0+\gamma_E)\Big] \nonumber\\
	&\quad- \frac{2\mu_{ab}}{9}\big\langle 4\pi\delta^3(r_{ab})\,W_{ab}\big\rangle\Big[\frac{3}{r_0} - 5\mu_{ab}e_ae_b\,(\ln r_0+\gamma_E)\Big] \nonumber\\
	&\quad- \frac13\big\langle\vec p_{ab}\,4\pi\delta^3(r_{ab})\,\vec p_{ab}\big\rangle\Big[\frac{1}{r_0} - \mu_{ab} e_ae_b\,(\ln r_0+\gamma_E)\Big]\bigg\}, \label{r6def}
\end{align}
where $\theta$ is the Heaviside function, $\gamma_E$ is the Euler--Mascheroni constant, and the subtracted terms follow from the Taylor coefficients of the pair density, Eq.~(\ref{rho3}) of Appendix~\ref{sec:cusp}.
With these definitions, the coefficients of Eq.~(\ref{fkexp}), the central result of this work, are
\begin{align}
	f_1 =&\; \langle\vec J^2\rangle, \qquad f_2 = -{\cal D}, \nonumber\\
	f_{5/2} =&\; \sum_{a<b} \beta_{ab}^2\sqrt{2\mu_{ab}}\,\big\langle 4\pi\delta^3(r_{ab})\big\rangle, \nonumber\\
	f_{3l} =&\; \sum_{a<b} \beta_{ab}^2\,\mu_{ab}\,e_ae_b\,\big\langle 4\pi\delta^3(r_{ab})\big\rangle, \label{res52}\\
	f_3 =&\; \sum_{a<b} \beta_{ab}^2\biggl\langle\frac{1}{r_{ab}^4} + \mu_{ab} e_ae_b\,4\pi\delta^3(r_{ab})\Big(\ln\frac{\mu_{ab}}{2}-1\Big)\biggr\rangle \nonumber\\
	&+ \sum_{\substack{a<b,c<d\\(a,b)\neq(c,d)}} \beta_{ab}\beta_{cd}\,\biggl\langle\frac{\vec r_{ab}\cdot\vec r_{cd}}{r_{ab}^3\,r_{cd}^3}\biggr\rangle, \label{res3}\\
	f_{7/2} =&\; -\sum_{a<b}\frac{\beta_{ab}^2}{\sqrt{2\mu_{ab}}}\bigg[\frac{7+\pi^2}{3}\,\mu_{ab}^2(e_ae_b)^2\big\langle 4\pi\delta^3(r_{ab})\big\rangle \nonumber\\
	&+ \frac73\,\mu_{ab}\,\big\langle 4\pi\delta^3(r_{ab})\,W_{ab}\big\rangle + \big\langle\vec p_{ab}\,4\pi\delta^3(r_{ab})\,\vec p_{ab}\big\rangle\bigg], \label{res72}\\
	f_{4l} =&\; -\sum_{a<b} \beta_{ab}^2 e_ae_b\bigg[\frac76\,\mu_{ab}^2(e_ae_b)^2\big\langle 4\pi\delta^3(r_{ab})\big\rangle \nonumber\\
	&+ \frac53\,\mu_{ab}\,\big\langle 4\pi\delta^3(r_{ab})\,W_{ab}\big\rangle + \frac12\,\big\langle\vec p_{ab}\,4\pi\delta^3(r_{ab})\,\vec p_{ab}\big\rangle\bigg], \label{res4l}\\
	f_4 =&\; -3\sum_{a<b}\frac{\beta_{ab}^2}{\mu_{ab}}\biggl\langle\frac{1}{r_{ab}^6}\biggr\rangle
	- \frac12\sum_a\frac{1}{m_a}\sum_{\substack{b,c\neq a\\ b\neq c}} \beta_{ab}\beta_{ac} \nonumber\\
	&\times\bigg\langle\frac{9\,(\hat r_{ab}\cdot\hat r_{ac})^2-3}{r_{ab}^3\,r_{ac}^3} + \frac{16\pi^2}{3}\,\delta^3(r_{ab})\,\delta^3(r_{ac})\bigg\rangle \nonumber\\
	&+ \sum_{a<b} \beta_{ab}^2 e_ae_b\bigg[\mu_{ab}^2(e_ae_b)^2\big\langle 4\pi\delta^3(r_{ab})\big\rangle \nonumber\\
	&\times\Big(\frac{43}{36}+\zeta(3)-\frac76\ln\frac{\mu_{ab}}{2}\Big) \nonumber\\
	&+ \mu_{ab}\,\big\langle 4\pi\delta^3(r_{ab})\,W_{ab}\big\rangle\Big(\frac{59}{18}-\frac53\ln\frac{\mu_{ab}}{2}\Big) \nonumber\\
	&+ \big\langle\vec p_{ab}\,4\pi\delta^3(r_{ab})\,\vec p_{ab}\big\rangle\Big(\frac{13}{12}-\frac12\ln\frac{\mu_{ab}}{2}\Big)\bigg], \label{res4}
\end{align}
where the cross terms of Eqs.~(\ref{res3}) and (\ref{res4}) include both orders of the two pairs.
The second term of Eq.~(\ref{res4}) involves pairs sharing the particle $a$, the first index of both $\beta$'s, with $\beta_{ba}=-\beta_{ab}$.
In its noncontact part, $[9(\hat r_{ab}\cdot\hat r_{ac})^2-3]\,|\Psi|^2$ is integrated over both solid angles at fixed $r_{ab}$ and $r_{ac}$
before either radial integration, as in dimensional regularization. The vanishing angular mean of the kernel then removes the leading singularity.
The next coefficient is
\begin{align}
	f_{9/2} =&\; \sum_{a<b}\frac{\beta_{ab}^2}{(2\mu_{ab})^{3/2}}\bigg[\Big(\frac{32}{15}+\frac{7\pi^2}{9}-\frac{\pi^4}{45}\Big) \nonumber\\
	&\times\mu_{ab}^4(e_ae_b)^4\big\langle4\pi\delta^3(r_{ab})\big\rangle \nonumber\\
	&+ \frac{13\,(7+\pi^2)}{9}\,\mu_{ab}^3(e_ae_b)^2\big\langle4\pi\delta^3(r_{ab})\,W_{ab}\big\rangle \nonumber\\
	&+ \frac{487}{90}\,\mu_{ab}^2\big\langle4\pi\delta^3(r_{ab})\,W_{ab}^2\big\rangle \nonumber\\
	&+ \frac{6+\pi^2}{3}\,\mu_{ab}^2(e_ae_b)^2\big\langle\vec p_{ab}\,4\pi\delta^3(r_{ab})\,\vec p_{ab}\big\rangle \nonumber\\
	&+ \frac{13}{3}\,\mu_{ab}\,\big\langle\vec p_{ab}\,4\pi\delta^3(r_{ab})\,W_{ab}\,\vec p_{ab}\big\rangle \nonumber\\
	&+ \frac43\,\big\langle p_{ab}^ip_{ab}^j\,4\pi\delta^3(r_{ab})\,p_{ab}^ip_{ab}^j\big\rangle_D \nonumber\\
	&+ \frac{29}{5}\,\mu_{ab}\,{\rm Re}\big\langle\vec\nabla\Psi\big|\,4\pi\delta^3(r_{ab})\,(\vec\nabla W_{ab})\big|\Psi\big\rangle \nonumber\\
	&+ \frac{13}{20}\,\mu_{ab}\,\big\langle4\pi\delta^3(r_{ab})\,\nabla^2W_{ab}\big\rangle\bigg] \nonumber\\
	&- \frac83\sum_{a<b}\frac{\beta_{ab}\,\mu_{ab}\,e_ae_b}{(2\mu_{ab})^{3/2}}\,\big\langle4\pi\delta^3(r_{ab})\,\vec\nabla\cdot\vO'\big\rangle \nonumber\\
	&+ f^{\rm DH}_{9/2}, \label{res92}\\
	f^{\rm DH}_{9/2} =& -2\sqrt2\sum_{a<b<c}\big(\eta_a+\eta_b+\eta_c\big)\big\langle4\pi\delta^3(r_{ab})\,4\pi\delta^3(r_{ac})\big\rangle, \nonumber\\
	\eta_c \equiv&\; \beta_{ac}\beta_{bc}\,e_ae_b\,\mu_{ab}\,\frac{\mu_{ac}+\sqrt{\mu_{ac}\mu_{bc}}+\mu_{bc}-m_c}{m_c\sqrt{\mu_{ac}\mu_{bc}}\,\big(\sqrt{\mu_{ac}}+\sqrt{\mu_{bc}}\big)}. \label{res92DH}
\end{align}
The coefficient of $\mu_{ab}^4(e_ae_b)^4\langle4\pi\delta^3(r_{ab})\rangle$ is the constant $c_V$ of the five-loop
hard-scale contribution, which we fix by the exact expansion for the $1S$ state of hydrogen, Eq.~(\ref{cvhydrogen}).
All other terms of $f_{9/2}$ are derived in Sec.~\ref{sec:f92}.
The double-hard (DH) term $f^{\rm DH}_{9/2}$ comes from the region
in which two relative momenta are hard simultaneously and is derived in Sec.~\ref{sec:doublehard} and Appendix~\ref{sec:massscales}. Its sum runs
over the triples of particles, and $\eta_a$ and $\eta_b$ follow from $\eta_c$ by cyclic permutations of $a$, $b$, $c$.
For Coulomb interactions, the second derivatives in Eq.~(\ref{res92}), taken as distributions in the coordinates of the other particles, are contact terms,
\begin{align}
	\nabla^2W_{ab} &= -4\pi\mu_{ab}^2\sum_{c\neq a,b}\Big[\frac{e_ae_c}{m_a^2}\,\delta^3(r_{ac}) + \frac{e_be_c}{m_b^2}\,\delta^3(r_{bc})\Big], \nonumber\\*
	\vec\nabla\cdot\vO' &= 4\pi\mu_{ab}\sum_{c\neq a,b}\Big[\frac{\beta_{ac}}{m_a}\,\delta^3(r_{ac}) - \frac{\beta_{bc}}{m_b}\,\delta^3(r_{bc})\Big],
	\label{contact92}
\end{align}
so that these terms, like $f^{\rm DH}_{9/2}$, are proportional to $\langle\delta^3(r_{ab})\,\delta^3(r_{ac})\rangle$ and contribute only at the coalescence
of three particles.

At each order the logarithms combine into $\ln(\mu_{ab}k/2)$. For instance, the $\delta$-function term of $f_{3l}\ln k+f_3$ is
$\beta_{ab}^2\mu_{ab} e_ae_b\langle4\pi\delta^3(r_{ab})\rangle\big(\ln\frac{\mu_{ab} k}{2}-1\big)$.

\subsection{Born--Oppenheimer limit}
In the BO approximation, with electrons $a$ of unit mass and charge $-1$ and infinitely heavy nuclei $X$ of charge $Z_X$,
one has $\beta_{aX}=Z_X$, $e_ae_X=-Z_X$, and $\mu_{aX}=1$, while electron-electron and nucleus-nucleus pairs do not contribute. The coefficients beyond $f_3$ then become
\begin{align}
	f^{\rm BO}_{7/2} =&\; -\frac{1}{\sqrt2}\sum_{a,X} Z_X^2\bigg[\frac{7+\pi^2}{3}\,Z_X^2\big\langle 4\pi\delta^3(r_{aX})\big\rangle \nonumber\\
	&+ \frac73\big\langle 4\pi\delta^3(r_{aX})\,W_{aX}\big\rangle + \big\langle\vec p_a\,4\pi\delta^3(r_{aX})\,\vec p_a\big\rangle\bigg], \label{res72BO}\\
	f^{\rm BO}_{4l} =&\; \sum_{a,X} Z_X^3 \bigg[ \frac{7}{6}\, Z_X^2 \big\langle 4\pi\delta^3(r_{aX})\big\rangle
	+ \frac{5}{3}\, \big\langle 4\pi\delta^3(r_{aX})\, W_{aX}\big\rangle \nonumber\\
	&+ \frac{1}{2}\,\big\langle \vec p_{a}\, 4\pi\delta^3(r_{aX})\, \vec p_{a}\big\rangle \bigg], \label{res4lBO}\\
	f^{\rm BO}_4 =&\; -\frac{1}{2}\sum_a \big\langle \nabla^i_a\nabla^j_a V_a\; \nabla^i_a\nabla^j_a V_a \big\rangle \nonumber\\
	&- \sum_{a,X} Z_X^3 \bigg[ Z_X^2 \big\langle 4\pi\delta^3(r_{aX})\big\rangle \Big(\frac{43}{36} + \zeta(3) + \frac76 \ln 2\Big) \nonumber\\
	&+ \big\langle 4\pi\delta^3(r_{aX})\, W_{aX}\big\rangle \Big(\frac{59}{18} + \frac53 \ln 2\Big) \nonumber\\
	&+ \big\langle \vec p_{a}\, 4\pi\delta^3(r_{aX})\, \vec p_{a}\big\rangle \Big(\frac{13}{12} + \frac12 \ln 2\Big)\bigg], \label{res4BO}\\
	f^{\rm BO}_{9/2} =&\; \frac{1}{2\sqrt2}\sum_{a,X} Z_X^2\bigg[\Big(\frac{32}{15}+\frac{7\pi^2}{9}-\frac{\pi^4}{45}\Big) Z_X^4\big\langle4\pi\delta^3(r_{aX})\big\rangle \nonumber\\
	&+ \frac{13\,(7+\pi^2)}{9}\,Z_X^2\big\langle4\pi\delta^3(r_{aX})\,W_{aX}\big\rangle \nonumber\\
	&+ \frac{487}{90}\big\langle4\pi\delta^3(r_{aX})\,W_{aX}^2\big\rangle \nonumber\\
	&+ \frac{6+\pi^2}{3}\,Z_X^2\big\langle\vec p_a\,4\pi\delta^3(r_{aX})\,\vec p_a\big\rangle \nonumber\\
	&+ \frac{13}{3}\big\langle\vec p_a\,4\pi\delta^3(r_{aX})\,W_{aX}\,\vec p_a\big\rangle \nonumber\\
	&+ \frac43\big\langle p_a^ip_a^j\,4\pi\delta^3(r_{aX})\,p_a^ip_a^j\big\rangle_D \nonumber\\
	&+ \frac{29}{5}\,{\rm Re}\big\langle\vec\nabla_a\Psi\big|\,4\pi\delta^3(r_{aX})\,(\vec\nabla_aW_{aX})\big|\Psi\big\rangle\bigg] \nonumber\\
	&+ \frac{7}{20\sqrt2}\sum_X Z_X^2\sum_{a<b}\big\langle4\pi\delta^3(r_{aX})\,4\pi\delta^3(r_{bX})\big\rangle, \label{res92BO}
\end{align}
where $V_a = -\sum_X Z_X/r_{aX}$ is the potential of the nuclei at the position of electron $a$, and $W_{aX} = H - p_a^2/2 + Z_X/r_{aX} - E$.
In the first term of Eq.~(\ref{res4BO}), the products involving a single nucleus are regularized as $\langle 1/r^6\rangle$ in Eq.~(\ref{r6def}),
and in the products with two different nuclei the integration over the direction of $\vec r_{aX}$ around each nucleus is performed first.
In Eq.~(\ref{res92BO}), the first coefficient is $c_V$, as in Eq.~(\ref{res92}), and $\vec\nabla_aW_{aX}$ is the gradient of the potential of the other electrons and nuclei at the position of electron $a$. The term
with $\vec\nabla\cdot\vO'$ vanishes, and the last term combines $f^{\rm DH}_{9/2}$, which gives $Z_X^2/\sqrt2$ for each pair of electrons, with the
electron-electron contact terms of $\nabla_a^2W_{aX}$.

% =====================================================================================================
\section{Method}\label{sec:method}
% =====================================================================================================
\subsection{Soft and hard scales}
The function $\ft(k)$ of Eq.~(\ref{ftilde}) receives contributions from two regions of the momenta of the intermediate states,
and, from the order $k^{-9/2}$ on, also from the double-hard region of Sec.~\ref{sec:powercounting}.
In the soft region all momenta are of atomic size, and the resolvent can be expanded in powers of $(H-E)/k$,
\begin{align}
	\ft_{\rm soft}(k) = \sum_{n\geq0}\frac{(-1)^n}{k^{n+1}}\,\big\langle\vO\,(H-E)^n\,\vO\big\rangle.
	\label{softexp}
\end{align}
This is a series in integer powers of $1/k$ with $k$-independent coefficients, in which the term with $n=0$ contributes to $f_3$
and the term with $n=1$ to $f_4$.
Since $\vO$ behaves as $r_{ab}^{-2}$ at the coalescence points, the expectation values of Eq.~(\ref{softexp}) contain $r_{ab}^{-4}$, $r_{ab}^{-6}$, \ldots\ and are in general divergent.
These divergences are canceled by the hard region, in which the relative momentum of a single pair is large, $p\equiv|\vec p_{ab}|\sim m$, with
\begin{align}
	m \equiv \sqrt{2\mu_{ab}k},
\end{align}
which should not be confused with the particle masses $m_a$. In this region the kinetic energy $p^2/(2\mu_{ab})$ is of the order of $k$ and
the remaining terms of $H-E$ are small, so that the resolvent can be expanded as
\begin{align}
	\frac{1}{H-E+k} ={}& G_k - G_k\,(V+W)\,G_k \nonumber\\
	&+ G_k\,(V+W)\,G_k\,(V+W)\,G_k - \ldots, \nonumber\\
	G_k \equiv{}& \frac{2\mu}{p^2+m^2},
	\label{resexp}
\end{align}
with $\mu\equiv\mu_{ab}$, $V\equiv V_{ab}$, and $W\equiv W_{ab}$ of Eq.~(\ref{Wdef}). In the hard region, $\beta\equiv\beta_{ab}$, $\vec r\equiv\vec r_{ab}$, and $\vec p\equiv\vec p_{ab}$
likewise refer to this pair, and $\vO$ stands for $\vO_{ab}$ of Eq.~(\ref{r3}).
The contributions of the hard region are the only source of half-integer powers of $1/k$ and of $\ln k$ in Eq.~(\ref{ftexp}).

Near the coalescence point, the external wave function is the sum $\Psi=\Psi_s+\Psi_t$ of its soft part, the terms of the coalescence
expansion of Appendix~\ref{sec:cusp} that are analytic in $\vec r$,
\begin{align}
	\Psi_s = \psi_0 + r^i\,\psi_1^i + r^2\,\psi_2 + \ldots, \qquad \psi_2 = \frac{\mu}{d}\,W_0\,\psi_0,
	\label{psisoft}
\end{align}
and its hard tail $\Psi_t$, the terms with the nonanalytic powers $r^{n+2l\epsilon}$, $n,l\geq1$, which are generated by the Coulomb interaction
of the pair, such as Kato's cusp term $\mu e_ae_b\, r\,\psi_0$~\cite{Kato1957}. In $d=3-2\epsilon$ dimensions these powers differ from the analytic
ones, so the split is unique. Here $d$ is the dimension of space, and $\psi_0\equiv\Psi|_{\vec r=0}$, the $P$-wave gradient
$\psi_1^i\equiv\nabla^i\Psi_s|_{\vec r=0}$, which is the direction average of Eq.~(\ref{gradME}), and $W_0\equiv W|_{\vec r=0}$ depend on the coordinates other than $\vec r$. The hard tail does not
contribute to $\psi_0$ and $\psi_1^i$, because for ${\rm Re}\,\epsilon>0$ its terms and their gradients vanish at $\vec r=0$ as powers of $r^{2\epsilon}$,
and we take $\vec r\to0$ before $\epsilon\to0$. The analytic part
of the Schr\"odinger equation, $\big(\frac{p^2}{2\mu}+W\big)\Psi_s=0$, fixes $\psi_2$. Since the gradient of $\Psi_t$, which contains the cusp,
vanishes at $\vec r=0$, the direction average of the squared gradient equals the square of the averaged gradient in $d$ dimensions, and both give
\begin{align}
	\big\langle\vec p\,\delta^d(r)\,\vec p\big\rangle
	= \big\langle\psi_1^i\big|\psi_1^i\big\rangle = \big\langle\vec p\,\delta^3(r)\,\vec p\big\rangle + O(\epsilon),
	\label{pdps}
\end{align}
where $\langle\psi_1^i|\psi_1^i\rangle$, summed over $i$, denotes the integral over the remaining coordinates, and the last equality holds with the definition of Eq.~(\ref{gradME}) (see Appendix~\ref{sec:cusp3}).
The nonanalytic part of the Schr\"odinger equation, solved by iteration, gives the hard tail
\begin{align}
	\Psi_t = \sum_{n\geq0}\big[G_0\,(V+W)\big]^n\,G_0V\,\Psi_s, \qquad G_0 \equiv -\frac{2\mu}{p^2}.
\end{align}
Each factor $G_0V$ raises the power of $r$ by one and each factor $G_0W$ by two. With $r\sim1/m$, these are the factors $\mu e_ae_b/m$ and $\mu W_0/m^2$
of the power counting of Sec.~\ref{sec:powercounting}, so that only finitely many terms contribute at a given order in $1/k$. In momentum space all the hard- and mixed-scale contributions are then products of the vertices
\begin{align}
	\langle \vec p\,|V|\,\vec p\,'\rangle &= \frac{4\pi e_ae_b}{(\vec p-\vec p\,')^2}, \qquad W\to W_0, \nonumber\\
	\langle \vec p\,|{\cal O}^j|\,\vec p\,'\rangle &= -\frac{4\pi i \beta_{ab}\,(p-p')^j}{(\vec p-\vec p\,')^2},
	\label{vertices}
\end{align}
and of the propagators $G_0$ and $G_k$, where each insertion between two propagators $G_k$ carries a factor of $-1$ from Eq.~(\ref{resexp}).
We write such a product as a chain $\langle s_L|X_1 P_1 X_2 \ldots X_n|s_R\rangle$ of vertices $X_i$ and propagators $P_i$ between
the soft states $s_{L,R}$ of Eq.~(\ref{psisoft}). The soft states carry zero momentum, and a factor $r^i$ of a soft state becomes the derivative
$-i\partial_{p'^i}$ of the rest of the chain in the ket and $i\partial_{p^i}$ in the bra, taken at $\vec p\,'=0$ and $\vec p=0$, respectively. Thus $\psi_1$ enters through
$\psi_1^{i*}\psi_1^j\,\partial_{p^i}\partial_{p'^j}$, where the rotational invariance of the vacuum integrals reduces $\psi_1^{i*}\psi_1^j$ to $\delta^{ij}\psi_1^{k*}\psi_1^k/d$, and $\psi_2$ through $-\psi_2\nabla^2_{p'}$ in the ket. For instance, the leading term is $\langle\psi_0|\vO G_k\vO|\psi_0\rangle$.
In the chains with $n_V$ Coulomb exchanges and no other insertions, each exchange stands in the hard tail of the bra, in the resolvent,
or in the hard tail of the ket. With $n_L$, $n_G$, and $n_R$ exchanges in these three positions, the chains add up to
\begin{align}
	\mathcal{C}_{n_V}[s_L,s_R] \equiv{}& \sum_{n_L+n_G+n_R=n_V}(-1)^{n_G}\,\langle s_L|(VG_0)^{n_L} \nonumber\\*
	&\times\vO G_k\,(VG_k)^{n_G}\,\vO\,(G_0V)^{n_R}|s_R\rangle,
	\label{chainV}
\end{align}
and we write $\mathcal{C}_{n_V}[s]\equiv\mathcal{C}_{n_V}[s,s]$. For $n_V=1$, the hard part of the $k^{-1}$ term of $\ft$ is
$\mathcal{C}_1[\psi_0]=-\langle\psi_0|\vO G_kVG_k\vO|\psi_0\rangle + 2\langle\psi_0|VG_0\vO G_k\vO|\psi_0\rangle$, where the factor of 2
combines the mirror chains $(n_L,n_G,n_R)=(1,0,0)$ and $(0,0,1)$.
With $n_W$ insertions of $W$ in addition, we denote the sum over all chains with $n_V$ factors $V$ and $n_W$ factors $W$ by
$\mathcal{C}_{n_V,n_W}[s_L,s_R]$, with the sign $(-1)^{n_G}$, where $n_G$ now counts all insertions in the resolvent, so that
$\mathcal{C}_{n_V}\equiv\mathcal{C}_{n_V,0}$. A hard tail is generated by the Coulomb interaction of the pair, so in a tail the vertex
next to the soft state is always $V$.

\subsection{Power counting}\label{sec:powercounting}
Each loop contributes a factor of $m^d$ from the integration measure, each hard propagator a factor of $\mu\,m^{-2}$, and each vertex $V$ or $\vO$,
which goes as $e_ae_b/q^2$ or $\beta\,\vec q/q^2$ in momentum space, a factor of $e_ae_b\,m^{-2}$ or $\beta\,m^{-1}$. Relative to the leading
hard-scale term, $\langle\psi_0|\vO G_k\vO|\psi_0\rangle\sim m^{-1}$, each insertion of $V$, which comes together with an additional loop and
a hard propagator, costs a factor of $\mu e_ae_b/m$, each insertion of $W$ a factor of $\mu W_0/m^2$, and each derivative acting on the
soft wave function a factor of $m^{-1}$. A contribution with $n_V$ Coulomb exchanges, $n_W$ insertions of $W$, and $n_\partial$ derivatives is
thus of the order $k^{-(1+n_V+2n_W+n_\partial)/2}$ in $\ft$ and contributes to $f_{(5+n_V+2n_W+n_\partial)/2}$. The Taylor term of $W$ of the order $r_{ab}^n$ counts as an insertion of $W$ with $n$ further
derivatives, and terms with an odd total number of derivatives vanish by the rotational invariance of the vacuum integrals. Consequently, the hard and mixed scales contribute through
$(n_V,n_W,n_\partial)=(0,0,0)$ to $f_{5/2}$, through $(1,0,0)$ to $f_3$, through $(2,0,0)$, $(0,1,0)$, and $(0,0,2)$ to $f_{7/2}$,
and through $(3,0,0)$, $(1,1,0)$, and $(1,0,2)$ to $f_4$, while the terms of $W$ linear and quadratic in $\vec r_{ab}$ contribute first to $f_{9/2}$. We refer to the terms with $n_W=n_\partial=0$ as hard-scale contributions and
to the others as mixed-scale contributions. The terms with two derivatives contain $\psi_1$ and $\nabla^2\Psi_s$, and the Schr\"odinger
equation reduces the latter to $2\mu W_0\psi_0$, which gives the state $\psi_2$. The two derivatives are thus traded for a factor $\mu W_0$,
and the terms with $\psi_2$ count as insertions of $W$, with $n_W=1$.

The cross terms $\langle\vO_{ab}\,(H-E+k)^{-1}\vO_{cd}\rangle$ with $(a,b)\neq(c,d)$ contain only one vertex that transfers a large momentum $p_{ab}$,
because $\vO_{cd}$ is smooth at $\vec r_{ab}=0$. In their single-pair hard region, $\vO_{cd}$ acts as a soft factor of the external state, and a Coulomb
exchange of the pair is needed to make the momentum hard. The leading term of this region, of the order $k^{-4}$, is odd in the loop momentum and vanishes,
so that this region contributes first at the order $k^{-9/2}$. Up to $f_4$ the cross terms are therefore fully accounted for
by the soft expansion~(\ref{softexp}). The region in which two relative momenta are hard simultaneously needs a vertex on each pair of three coalescing particles,
the operators $\vO$ of two pairs and a Coulomb exchange of the third pair. Relative to $f_{5/2}$, this exchange and the confinement of the second
relative coordinate to a volume of the order $m^{-3}$ cost a factor of the order $m^{-4}\propto k^{-2}$, so this region enters at the order $k^{-9/2}$ as well [Eq.~(\ref{DHint})]. Consequently, up to $f_4$ all massive lines of the hard- and mixed-scale integrals
carry the same mass $m$, and the integrals depend on a single scale. Two different scales appear first in the double-hard region,
as discussed in Appendix~\ref{sec:massscales}.{\widowpenalty=10000\par}

\subsection{Dimensional regularization}
The divergences of the soft and hard contributions are regularized by working in $d=3-2\epsilon$ dimensions,
where the Coulomb potential $1/r$ becomes $[1/r]_\epsilon = C_\epsilon\,r^{2\epsilon-1}$ (see Appendix~\ref{sec:cusp3}). Here and below,
$[x]_\epsilon$ denotes the $d$-dimensional form of $x$.
From every $L$-loop hard- or mixed-scale integral, and from the soft matrix elements whose poles it cancels, we pull out the factor $[(4\pi)^\epsilon\Gamma(1+\epsilon)]^L$.
It equals $1+O(\epsilon)$ and is common to the terms whose poles cancel, so it leaves their finite sum unchanged and removes $\ln4\pi$ and $\gamma_E$
from intermediate expressions, as in the $\overline{\rm MS}$ scheme.
A hard integral with $L$ loops carries the factor $m^{-2L\epsilon}$, so that its $1/\epsilon$ poles are accompanied by $\ln m = \frac12\ln(2\mu_{ab}k)$.
Since the soft expansion depends on $k$ only through the powers $k^{-n}$, all logarithms of $k$ originate from the hard and mixed scales.

% =====================================================================================================
\section{Derivation of the coefficients}\label{sec:derivation}
% =====================================================================================================
\subsection{\texorpdfstring{$f_{5/2}$, $f_{3l}$, and $f_3$}{f5/2, f3l, and f3}}\label{sec:f3}
\begin{figure}[tb]
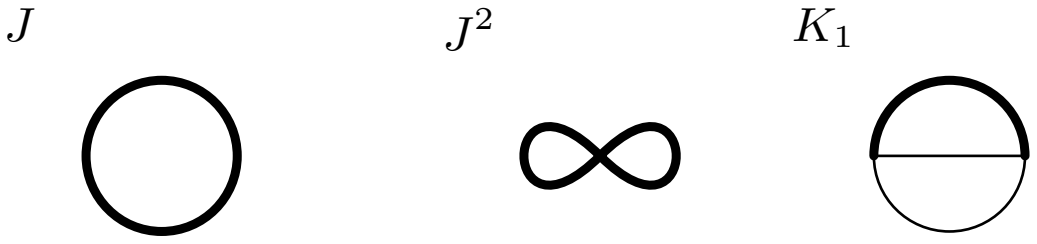

	\centering
	\setlength{\tabcolsep}{3pt}
	\begin{tabular}{c@{\hspace{8mm}}cc}
		\MIcell{$J$}{\miJ} & \MIcell{$J^2$}{\miJJ} & \MIcell{$K_1$}{\miKone}
	\end{tabular}
	\caption{One- and two-loop vacuum master integrals.
	Thin and thick lines denote massless, $1/p^2$, and massive, $1/(p^2+m^2)$, propagators, respectively, with
	$m=\sqrt{2\mu_{ab}k}$, and subscripts count the massive lines. Products of integrals are drawn as diagrams joined at a
	vertex. $K_1$ is the sunset $I(1,1,1,0,m)$ of Appendix~\ref{sec:masters}. All one-loop integrals reduce to $J$, and the
	sunset with two massive lines, $I(1,1,1,m,m)$, reduces to $J^2$.}
	\label{fig:mi12loop}
\end{figure}

The leading hard-scale term is finite in $d=3$. With the partial fractioning
$\frac{1}{p^2(p^2+m^2)} = \frac{1}{m^2}\big(\frac{1}{p^2}-\frac{1}{p^2+m^2}\big)$, where the scaleless integral of $1/p^2$ vanishes in dimensional regularization,
it reduces to the tadpole $J\equiv\int\frac{{\rm d}^dq}{(2\pi)^d}\frac{1}{q^2+m^2}$ of Fig.~\ref{fig:mi12loop}, equal to $-m/(4\pi)$ at $d=3$,
\begin{align}
	\langle\psi_0|\vO G_k\vO|\psi_0\rangle ={}& |\psi_0|^2 \int\frac{{\rm d}^dp}{(2\pi)^d}\,\frac{(4\pi\beta)^2}{p^2}\,\frac{2\mu}{p^2+m^2} \nonumber\\
	={}& -2\,(4\pi)\,\mu\beta^2\big\langle4\pi\delta^d(r)\big\rangle\,\frac{J}{m^2} \nonumber\\
	={}& \beta^2\sqrt{2\mu}\,\big\langle4\pi\delta^3(r)\big\rangle\,k^{-1/2},
\end{align}
and gives $f_{5/2}$ of Eq.~(\ref{res52}). The soft scale does not contribute at this order.

At the order $k^{-1}$ of $\ft$, the soft contribution is $\langle\vO^{\,2}\rangle$ from Eq.~(\ref{softexp}). Its equal-pair terms contain the singular
matrix element $\langle 1/r_{ab}^4\rangle$, which in $d$ dimensions is replaced by $\big\langle\big(\vec\nabla[1/r_{ab}]_\epsilon\big)^2\big\rangle$
(see Appendix~\ref{sec:dimreg6}),
\begin{align}
	\biggl\langle\biggl[\frac{1}{r^4}\biggr]_\epsilon\biggr\rangle ={}& \biggl\langle\frac{1}{r^4}\biggr\rangle + \mu e_ae_b\,\big\langle 4\pi\delta^d(r)\big\rangle\Big(\frac{1}{2\epsilon} - 2\Big),
	\label{r4eps}
\end{align}
with $\langle 1/r^4\rangle$ of Eq.~(\ref{r4def}), while the cross terms with $(a,b)\neq(c,d)$ are finite. The hard-scale part is
$\mathcal{C}_1[\psi_0]$ of Eq.~(\ref{chainV}). With the loop momenta $\vec p_1$ and $\vec p_2$, its two terms read
\begin{align}
	&-\langle\psi_0|\vO G_kVG_k\vO|\psi_0\rangle \nonumber\\
	&\;= -|\psi_0|^2\int\frac{{\rm d}^dp_1}{(2\pi)^d}\,\frac{{\rm d}^dp_2}{(2\pi)^d}\,\frac{4\pi i\beta\,p_1^j}{p_1^2}\,\frac{2\mu}{p_1^2+m^2} \nonumber\\
	&\qquad\times\frac{4\pi e_ae_b}{(\vec p_1-\vec p_2)^2}\,\frac{2\mu}{p_2^2+m^2}\,\frac{-4\pi i\beta\,p_2^j}{p_2^2}, \\
	&2\langle\psi_0|VG_0\vO G_k\vO|\psi_0\rangle \nonumber\\
	&\;= 2|\psi_0|^2\int\frac{{\rm d}^dp_1}{(2\pi)^d}\,\frac{{\rm d}^dp_2}{(2\pi)^d}\,\frac{4\pi e_ae_b}{p_1^2}\,\frac{-2\mu}{p_1^2} \nonumber\\
	&\qquad\times\frac{-4\pi i\beta\,(p_1-p_2)^j}{(\vec p_1-\vec p_2)^2}\,\frac{2\mu}{p_2^2+m^2}\,\frac{-4\pi i\beta\,p_2^j}{p_2^2}.
\end{align}
With $\vec p_1\cdot\vec p_2 = \frac12[p_1^2+p_2^2-(\vec p_1-\vec p_2)^2]$ and the partial fractioning above, they belong to the two-loop vacuum
families with one or two massive lines, that is, to products of the tadpoles $T(\lambda_1,\lambda_2)$ and to the sunsets
$I(\lambda_1,\lambda_2,\lambda_3,0,m)$ and $I(\lambda_1,\lambda_2,\lambda_3,m,m)$ of Appendix~\ref{sec:masters}. Their reduction by integration
by parts leads to the master integrals $J^2$ and $K_1$ of Fig.~\ref{fig:mi12loop},
\begin{align}
	&-\langle\psi_0|\vO G_kVG_k\vO|\psi_0\rangle + 2\langle\psi_0|VG_0\vO G_k\vO|\psi_0\rangle \nonumber\\
	&= -4\,(4\pi)^2\mu^2\beta^2 e_ae_b\big\langle4\pi\delta^d(r)\big\rangle \nonumber\\
	&\quad\times\bigg[\Big(\frac{J^2}{2(d-3)\,m^4} + \frac{K_1}{m^2}\Big) + \frac{(d-2)\,K_1}{m^2}\bigg] \nonumber\\
	&= \beta^2\mu e_ae_b\big\langle4\pi\delta^d(r)\big\rangle \nonumber\\
	&\quad\times\bigg[\big(1-2\ln2\big) + \Big(-\frac{1}{2\epsilon}+\ln(2\mu k)\Big)\bigg]k^{-1},
	\label{f3H}
\end{align}
where the last line holds with the factor $[(4\pi)^\epsilon\Gamma(1+\epsilon)]^2$ pulled out. The first term, with the Coulomb exchange
inside the resolvent, is finite. In terms of the sunsets, its contribution to the square bracket equals $[I(1,1,1,0,m)-I(1,1,1,m,m)]/m^2-J^2/(2m^4)$, and the poles
of the two sunsets, Eq.~(\ref{sunsetEps}), cancel. The second term, with the Coulomb exchange in the hard tail of the wave function, is
proportional to $K_1$ alone, and its pole cancels the pole of Eq.~(\ref{r4eps}). The sum of Eqs.~(\ref{r4eps}) and (\ref{f3H}) is free of
the regulator,
\begin{align}
	&\beta^2\mu e_ae_b\big\langle4\pi\delta^3(r)\big\rangle\Big(\frac{1}{2\epsilon}-2-\frac{1}{2\epsilon}+1-\ln2+\ln\mu k\Big) \nonumber\\
	&= \beta^2\mu e_ae_b\big\langle4\pi\delta^3(r)\big\rangle\Big(\ln\frac{\mu k}{2}-1\Big),
\end{align}
which together with $\beta^2\langle1/r^4\rangle$ and the cross terms yields $f_{3l}$ and $f_3$ of Eqs.~(\ref{res52}) and (\ref{res3}).

\subsection{\texorpdfstring{$f_{7/2}$}{f7/2}}
Since the soft expansion contains no half-integer powers of $1/k$, the coefficient $f_{7/2}$ is given entirely by the hard and mixed scales,
and the sum of these contributions is finite. In fact, each of the three structures identified in Sec.~\ref{sec:powercounting} is finite
separately. We denote their contributions from a given pair $(a,b)$ by $f^V_{7/2}$, $f^W_{7/2}$, and $f^\partial_{7/2}$.

The structure $(n_V,n_W,n_\partial)=(2,0,0)$ consists of the six chains of Eq.~(\ref{chainV}) with two Coulomb exchanges,
$f^V_{7/2}=\mathcal{C}_2[\psi_0]\,k^{3/2}$. After partial fractioning,
the integrals belong to the three-loop vacuum families with one
to three massive lines. Their reduction by integration by parts~\cite{LiteRed2012,LiteRed2014} leads to the five master integrals shown
in Fig.~\ref{fig:mi3loop}, all of which are products of $\Gamma$ functions (see Appendix~\ref{sec:masters}), and gives
\begin{align}
	f^{V}_{7/2} =&\; -8\,(4\pi)^3\mu^3 \beta^2(e_ae_b)^2\big\langle4\pi\delta^d(r)\big\rangle\,k^{3/2} \nonumber\\
	&\times\bigg[\frac{(d-1)^2}{4m^2}\,G_1 + \frac{d-1}{2(d-3)\,m^4}\,J K_1 \nonumber\\
	&+ \frac{(d-1)(6d^3-39d^2+70d-24)}{2(d-6)(d-4)(d-3)\,m^4}\,I_1 \nonumber\\
	&- \frac{d^2-8d+14}{4(d-2)(d-3)\,m^4}\,I_2 + \frac{J^3}{4(d-3)^2\,m^6}\bigg].
	\label{f72V}
\end{align}
The poles of the individual terms cancel, and in the limit $d\to3$
\begin{align}
	f^{V}_{7/2} = -\frac{7+\pi^2}{3}\,\frac{\beta^2\mu^2(e_ae_b)^2}{\sqrt{2\mu}}\,\big\langle 4\pi\delta^3(r)\big\rangle.
\end{align}

A single insertion of $W$, $(0,1,0)$, gives one-loop integrals, which, as for $f_{5/2}$, all reduce to the tadpole $J$,
\begin{align}
	f^{W}_{7/2} ={}& \big(\mathcal{C}_{0,1}[\psi_0] + 2\,\mathcal{C}_0[\psi_0,\psi_2]\big)\,k^{3/2} \nonumber\\
	={}& -2\,(4\pi)\,\mu^2\beta^2\big\langle4\pi\delta^d(r)\,W\big\rangle\,k^{3/2}\,\frac{J}{m^4} \nonumber\\
	&\times\Big[(d-4) - \frac{4(d-2)}{d}\Big] \nonumber\\
	={}& \Big(-1-\frac43\Big)\frac{\beta^2\mu}{\sqrt{2\mu}}\,\big\langle 4\pi\delta^3(r)\,W\big\rangle,
\end{align}
where the first term arises from the resolvent and the second from the $r^2$ term of the soft wave function. At $d=3$, the factor
in front of the square bracket equals $\beta^2\mu\langle4\pi\delta^3(r)\,W\rangle/\sqrt{2\mu}$, so that the two terms in the bracket become
the numbers in the last line. The one-loop terms below are normalized in the same way. Two derivatives, $(0,0,2)$, give again a tadpole,
\begin{equation}
	f^{\partial}_{7/2}=\mathcal{C}_0[\psi_1]k^{3/2} = 2\,(4\pi)\,\mu\beta^2\,4\pi\big\langle\psi_1^i\big|\psi_1^i\big\rangle\,k^{3/2}\frac{J}{m^4},
\end{equation}
which at $d=3$ equals $-\beta^2\,4\pi\langle\psi_1^i|\psi_1^i\rangle/\sqrt{2\mu}$. With Eq.~(\ref{pdps}), the sum of the three contributions, $f^{V}_{7/2} + f^{W}_{7/2} + f^{\partial}_{7/2}$, over all pairs yields the complete $f_{7/2}$, given by Eq.~(\ref{res72}).
\begin{figure}[tb]
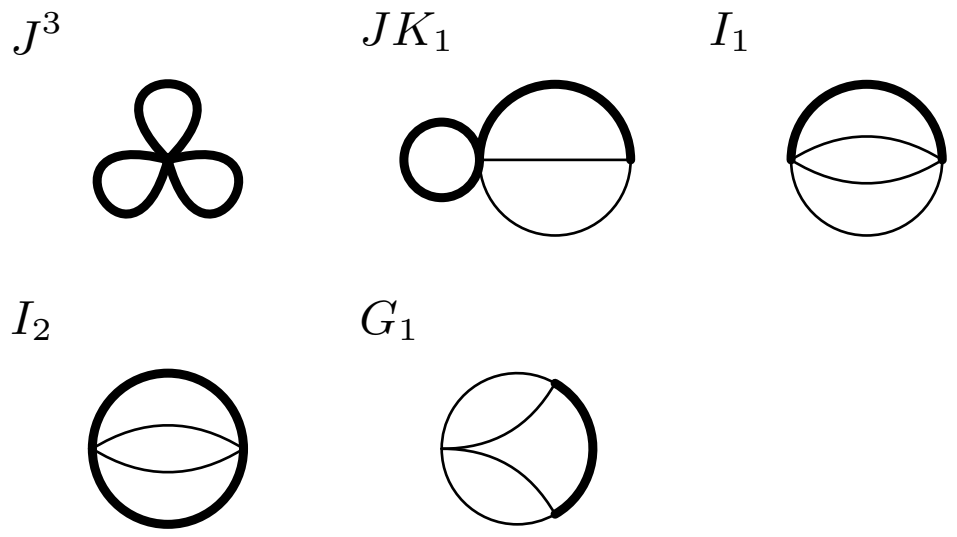

	\centering
	\setlength{\tabcolsep}{3pt}
	\begin{tabular}{ccc}
		\MIcell{$J^3$}{\miJJJ} & \MIcell{$J K_1$}{\miJK} & \MIcell{$I_1$}{\miIone} \\[2mm]
		\MIcell{$I_2$}{\miItwo} & \MIcell{$G_1$}{\miGone} &
	\end{tabular}
	\caption{Three-loop vacuum master integrals of the hard-scale contribution to $f_{7/2}$ and of the mixed-scale contributions to $f_{9/2}$. The line conventions are as in Fig.~\ref{fig:mi12loop}.}
	\label{fig:mi3loop}
\end{figure}

\subsection{\texorpdfstring{$f_{4l}$ and $f_4$}{f4l and f4}}\label{sec:f4}
At the order $k^{-2}$ of $\ft$, the coefficient $f_{4l}\ln k+f_4$ consists of a soft part, $f^{\rm soft}_4$, and,
for each pair $(a,b)$, of a mixed-scale part $f^{\rm mix}_4$ and a hard-scale part $f^{\rm hard}_4$. We go through them in this order.
We also show that the coefficient of the logarithm can be read off from the cutoff dependence of the soft matrix element alone,
without the need to evaluate the multiloop hard-scale integrals.

\subsubsection{Soft scale}
The soft contribution is the $n=1$ term of Eq.~(\ref{softexp}),
\begin{align}
	f^{\rm soft}_4 ={}& -\big\langle \vO\,(H-E)\,\vO \big\rangle = -\frac{1}{2}\Big\langle \big[{\cal O}^j,[H,{\cal O}^j]\big]\Big\rangle \nonumber\\
	={}& -\frac{1}{2}\sum_a \frac{1}{m_a} \big\langle \nabla_a^i {\cal O}^j\; \nabla_a^i {\cal O}^j \big\rangle,
	\label{f4L}
\end{align}
where only the kinetic energy survives in the double commutator, since $\vO$ commutes with the potential.
For $\vO$ of Eq.~(\ref{r3}), the gradient is $\nabla_a^i {\cal O}^j = -\sum_{b\ne a} \beta_{ab}\, T^{ij}(\vec r_{ab})$, with the tensor
\begin{align}
	T^{ij}(\vec r) \equiv \nabla^i \nabla^j \frac{1}{r} = \frac{3\,r^i r^j - \delta^{ij} r^2}{r^5} - \frac{4\pi}{3}\,\delta^{ij}\,\delta^3(r).
\end{align}
In other words, up to a factor of $-\frac12$, $f^{\rm soft}_4$ is the mass-weighted expectation value of the squared gradient of $\vO$, just as
the soft $k^{-1}$ term is the expectation value of $\vO^{\,2}$. Squaring the sum over pairs gives diagonal terms, with the same pair twice,
and cross terms of two pairs that share a particle,
\begin{align}
	f^{\rm soft}_4 ={}& -3\sum_{a<b} \frac{\beta_{ab}^2}{\mu_{ab}} \biggl\langle\biggl[\frac{1}{r_{ab}^6}\biggr]_\epsilon\biggr\rangle
	- \frac{1}{2}\sum_a \frac{1}{m_a} \sum_{\substack{b,c\ne a\\ b\ne c}} \beta_{ab}\,\beta_{ac} \nonumber\\
	&\times\bigg\langle \frac{9\,(\hat r_{ab}\cdot\hat r_{ac})^2-3}{r_{ab}^3\,r_{ac}^3} + \frac{16\pi^2}{3}\,\delta^3(r_{ab})\,\delta^3(r_{ac})\bigg\rangle.
	\label{f4Lsplit}
\end{align}
In the diagonal term, we have dropped the square of the contact term, $\propto[\delta^d(r_{ab})]^2$. It contains $\delta^d(0)=\int\frac{{\rm d}^dp}{(2\pi)^d}$,
a scaleless integral that vanishes in dimensional regularization. The products of the contact term with the regular part of $T^{ij}$ vanish as well,
because the regular part is traceless.
Near $r_{ab}=0$ the cross term goes as $1/r_{ab}^3$, which is logarithmically divergent by power counting, but the angular average of $9(\hat r_{ab}\cdot\hat r_{ac})^2-3$
is zero, so the term is finite if the angular integration is done first.
Its contact part, $\frac{16\pi^2}{3}\langle\delta^3(r_{ab})\,\delta^3(r_{ac})\rangle$, is nonzero only at the
coalescence of three particles.
Since electron-electron pairs do not contribute ($\beta_{ab}=0$), the particle $a$ shared by two electrons $b$ and $c$ has a different charge-to-mass ratio,
such as a nucleus or a positron, and the contact part carries its inverse mass $1/m_a$. For a nucleus, it is therefore a recoil effect and vanishes in the BO approximation, even though two electrons and a nucleus do coalesce there. (An electron shared by two nuclei would require the two nuclei to coincide.)
In the BO approximation, Eq.~(\ref{f4L}) thus reduces to the squared gradient of the electric field of the nuclei at the positions of the electrons,
the first term of Eq.~(\ref{res4BO}).

The diagonal term is singular. If we cut off the integral at $r_{ab}=r_0$, $\langle 1/r_{ab}^6\rangle$ contains
power-law and logarithmic divergences, and up to terms of the order $r_0^0$,
\begin{equation}
	\bigg\langle \frac{\theta(r_{ab}-r_0)}{r_{ab}^6} \bigg\rangle = 4\pi \bigg[ \frac{\rho_0}{3\,r_0^3} +
	\frac{\rho_1}{2\,r_0^2} + \frac{\rho_2}{r_0} - \rho_3 \ln r_0 \bigg],
	\label{r6cut}
\end{equation}
where the $\rho_n$ are the Taylor coefficients of the spherically averaged pair density, Eq.~(\ref{rho3}). These divergent terms are
the ones subtracted in Eq.~(\ref{r6def}). In dimensional regularization, the power-law divergences do not appear, and the logarithm becomes a pole.
Using the $d$-dimensional pair density of Appendix~\ref{sec:dimreg6}, we find for the first term of Eq.~(\ref{f4Lsplit})
\begin{align}
	&-\frac{\beta^2}{2\mu} \Big\langle \big(\nabla^i\nabla^j [1/r]_\epsilon\big)^2 \Big\rangle
	= -3\,\frac{\beta^2}{\mu} \biggl\langle\frac{1}{r^6}\biggr\rangle \nonumber\\
	&+ \beta^2 \bigg[ \mu^2 (e_ae_b)^3 \big\langle 4\pi\delta^d(r)\big\rangle \Big(-\frac{7}{24\,\epsilon} + \frac{55}{18}\Big) \nonumber\\
	&+ \mu\, e_ae_b \big\langle 4\pi\delta^d(r)\,W\big\rangle \Big(-\frac{5}{6\,\epsilon} + \frac{79}{18}\Big) \nonumber\\
	&+ e_ae_b\,4\pi\big\langle\psi_1^i\big|\psi_1^i\big\rangle \Big(-\frac{1}{4\,\epsilon} + \frac{5}{4}\Big) \bigg],
	\label{r6eps}
\end{align}
with $\langle 1/r^6\rangle$ of Eq.~(\ref{r6def}). Each pole in the square bracket is canceled by hard- or mixed-scale integrals with a
certain number of loops $L$, namely, $L=4$ for the first term and $L=2$ for the other two. From each term we therefore pull out the factor
$[(4\pi)^\epsilon\Gamma(1+\epsilon)]^L$ with the corresponding value of $L$.

\subsubsection{Mixed scale}
The structure $(n_V,n_W,n_\partial)=(1,1,0)$ consists of the chains with one Coulomb exchange $V$ and one insertion of $W$ between
the states $\psi_0$ and of the chains with one $V$ between the states $\psi_0$ and $\psi_2$. They lead to two-loop integrals. As for $f_3$,
these belong to the two-loop vacuum families with one or two massive lines, and integration by parts reduces them to the master integrals
$J^2$ and $K_1$ of Fig.~\ref{fig:mi12loop},
\begingroup\medmuskip=2mu\thickmuskip=3mu
\begin{align}
	f^{{\rm mix},W}_{4} =&\; \big(\mathcal{C}_{1,1}[\psi_0] + 2\,\mathcal{C}_1[\psi_0,\psi_2]\big)\,k^2 \nonumber\\*
	=&\; -8\,(4\pi)^2\mu^3\beta^2 e_ae_b\big\langle4\pi\delta^d(r)\,W\big\rangle\,k^2 \nonumber\\
	&\times\frac{d^2-6d+4}{d}\bigg[\frac{J^2}{2(d-3)\,m^6} + \frac{(d-1)\,K_1}{m^4}\bigg] \nonumber\\*
	=&\; \frac56\,\beta^2\mu e_ae_b \big\langle 4\pi\delta^d(r)W\big\rangle\Big(\frac{1}{\epsilon} - \frac43 - 2\ln\frac{\mu k}{2}\Big).
	\label{f4mixW}
\end{align}
\endgroup
The terms with one $V$ and the gradient $\psi_1$ of the wave function, $(1,0,2)$, are $f^{{\rm mix},\partial}_{4}=\mathcal{C}_1[\psi_1]\,k^2$
and reduce to the same two master integrals,
\begingroup\medmuskip=2mu\thickmuskip=3mu
\begin{align}
	f^{{\rm mix},\partial}_{4} ={}& 4\,(4\pi)^2\mu^2\beta^2 e_ae_b\,4\pi\big\langle\psi_1^i\big|\psi_1^i\big\rangle\,k^2 \nonumber\\
	&\times\bigg[\frac{d^2-6d+12}{2(d-3)\,d\,m^6}\,J^2 + \frac{2}{m^4}\,K_1\bigg] \nonumber\\
	={}& \beta^2 e_ae_b\,4\pi\big\langle\psi_1^i\big|\psi_1^i\big\rangle\Big(\frac{1}{4\,\epsilon} - \frac16 - \frac12\ln\frac{\mu k}{2}\Big),
	\label{f4mixD}
\end{align}
\endgroup
where, in the last lines of Eqs.~(\ref{f4mixW}) and (\ref{f4mixD}), the factor $[(4\pi)^\epsilon\Gamma(1+\epsilon)]^2$ has been pulled out
as in Eq.~(\ref{r6eps}). The pole of $f^{{\rm mix},W}_{4}$
cancels that of the second term in the square bracket of Eq.~(\ref{r6eps}), and the pole of $f^{{\rm mix},\partial}_{4}$ cancels that of the third.

\subsubsection{Hard scale}
\begin{figure}[tb]
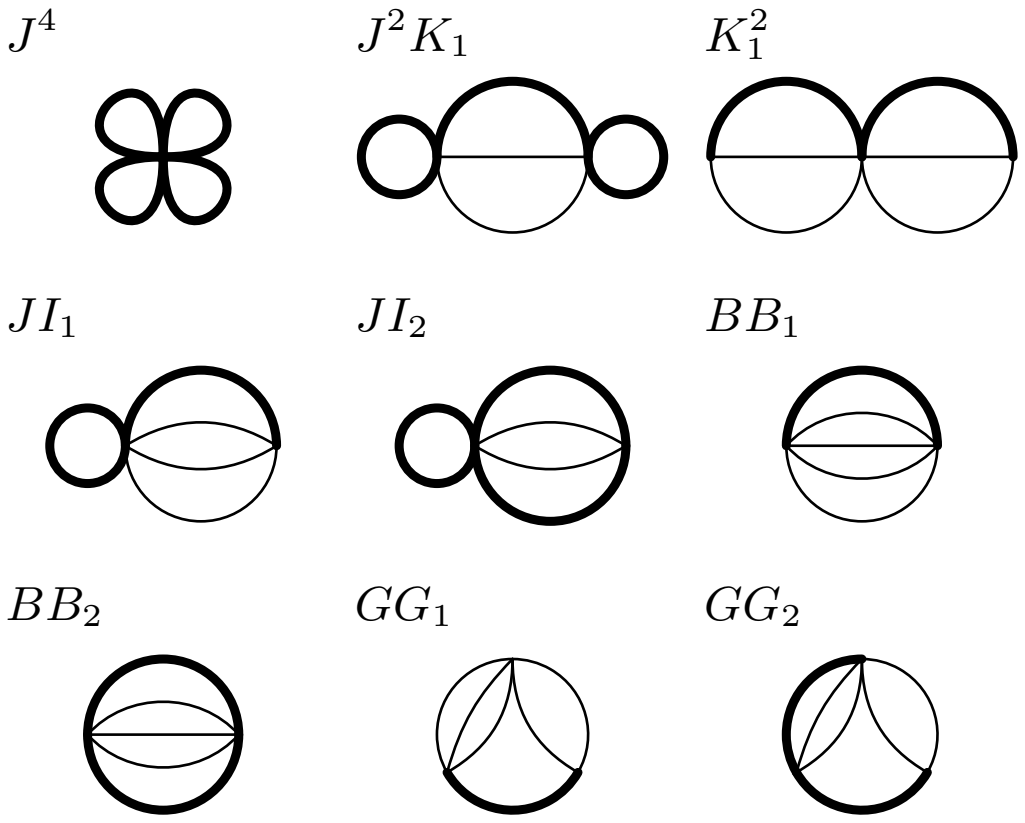

	\centering
	\setlength{\tabcolsep}{3pt}
	\begin{tabular}{ccc}
		\MIcell{$J^4$}{\miJJJJ} & \MIcell{$J^2 K_1$}{\miJJK} & \MIcell{$K_1^2$}{\miKK} \\[2mm]
		\MIcell{$J I_1$}{\miJIone} & \MIcell{$J I_2$}{\miJItwo} & \MIcell{$BB_1$}{\miBBone} \\[2mm]
		\MIcell{$BB_2$}{\miBBtwo} & \MIcell{$GG_1$}{\miGGone} & \MIcell{$GG_2$}{\miGGtwo}
	\end{tabular}
	\caption{Four-loop vacuum master integrals of the hard-scale contribution to $f_4$. The line conventions and the
	lower-loop factors $J$, $K_1$, and $I_{1,2}$ are as in Figs.~\ref{fig:mi12loop} and~\ref{fig:mi3loop}, and subscripts
	count the massive lines. All master integrals except $GG_2$ are products of $\Gamma$ functions (see Appendix~\ref{sec:masters}).}
	\label{fig:mi4loop}
\end{figure}

The hard-scale part has three Coulomb exchanges, $(3,0,0)$, and consists of the ten chains of Eq.~(\ref{chainV}),
$f^{\rm hard}_4=\mathcal{C}_3[\psi_0]\,k^2$. After partial fractioning, all integrals belong to four-loop vacuum families with one to four massive lines.
LiteRed~\cite{LiteRed2012,LiteRed2014} reduces them to the nine master integrals of Fig.~\ref{fig:mi4loop}, and we obtain
\begin{align}
	f^{\rm hard}_{4} ={}& -16\,(4\pi)^4\mu^4\beta^2(e_ae_b)^3\big\langle4\pi\delta^d(r)\big\rangle\,k^2 \nonumber\\
	&\times\bigg[\frac{J^4}{8(d-3)^3\,m^8} + \frac{d-1}{4(d-3)^2\,m^6}\,J^2K_1 \nonumber\\
	&+ \frac{(d-1)^2}{8(d-3)\,m^4}\,K_1^2 - \frac{d^2-8d+14}{4(d-3)^2(d-2)\,m^6}\,JI_2 \nonumber\\
	&+ \frac{(d-1)(6d^3-39d^2+70d-24)}{4(d-6)(d-4)(d-3)^2\,m^6}\,JI_1 \nonumber\\
	&+ \frac{(d-1)\,P(d)}{4(d-3)^2(d-2)\,m^6}\,BB_1 \nonumber\\
	&+ \frac{(2d-5)(3d^2-20d+31)}{12(d-3)^2(d-2)\,m^6}\,BB_2 \nonumber\\
	&+ \frac{(d-1)^2(6d^3-39d^2+70d-24)}{4(d-6)(d-4)(d-3)\,m^4}\,GG_1 \nonumber\\
	&- \frac{(d-1)(d^2-8d+14)}{4(d-3)(d-2)\,m^4}\,GG_2\bigg],
	\label{f4Hred}
\end{align}
with $P(d)\equiv(2d-5)(15d^6-193d^5+1012d^4-2930d^3+5556d^2-7232d+4800)/[(d-6)(d-5)(d-4)^2]$.
Eight of the nine master integrals are products of $\Gamma$ functions, because their massless subdiagrams integrate to powers of the momentum.
The ninth, $GG_2$, is a ${}_3F_2$ function at unit argument, Eq.~(\ref{gg2closed}).
Through the master integrals and their coefficients, with up to $(d-3)^{-3}$, the individual terms have $1/\epsilon^3$ and $1/\epsilon^2$ poles, but these cancel in the sum. Pulling out the factor
$[(4\pi)^\epsilon\Gamma(1+\epsilon)]^4$, we find
\begin{align}
	f^{\rm hard}_{4} ={}& \beta^2\,\mu^2 (e_ae_b)^3 \big\langle 4\pi\delta^d(r)\big\rangle \nonumber\\*
	&\times\Big(\frac{7}{24\,\epsilon} - \frac{67}{36} + \zeta(3) - \frac76\ln\frac{\mu k}{2}\Big).
	\label{f4H}
\end{align}
The remaining $1/\epsilon$ pole cancels that of the first term in the square bracket of Eq.~(\ref{r6eps}).

\subsubsection{Logarithmic term}
The coefficient of $\ln k$ can be obtained without evaluating the hard-scale integrals. A logarithm of $k$ always comes together with a $1/\epsilon$ pole of
the hard or mixed scale, and these poles are there to cancel the ultraviolet pole of the soft matrix element $\langle[1/r^6_{ab}]_\epsilon\rangle$.
The argument is simplest with the cutoff of Eq.~(\ref{r6cut}). The hard and mixed scales describe the region $r_{ab}<r_0$, and since, at a fixed order in $\mu e_ae_b$ and $W_0$, their only
scale is $m$, they can depend on the cutoff only through $r_0\,m$. To cancel the term $-4\pi\rho_3\ln r_0$ of the soft part, they must therefore
contain $+4\pi\rho_3\ln(r_0 m)$, and what is left is $4\pi\rho_3\ln m = 2\pi\rho_3\ln(2\mu_{ab}k)$. With the prefactor of the first term in
Eq.~(\ref{f4Lsplit}), this gives
\begin{align}
	f_{4l} = -\frac{3}{2}\sum_{a<b} \frac{\beta_{ab}^2}{\mu_{ab}}\, 4\pi\rho_3^{(ab)}.
	\label{f4lrho}
\end{align}
Inserting $\rho_3$ from Eq.~(\ref{rho3}) gives $f_{4l}$ of Eq.~(\ref{res4l}). For an atom with a fixed nucleus of charge $Z$
($\beta_{aX}=Z$, $\mu_{aX}=1$), the sum over the electrons takes a particularly simple form, $f_{4l}=-\pi Z^2\bar\rho_e'''(0)$, where
$\bar\rho_e$ is the spherically averaged electron density around the nucleus. Fournais, Hoffmann-Ostenhof, and S{\o}rensen~\cite{Fournais2008}
derived $\bar\rho_e'''(0)$ for atoms, with the gradient taken after the nuclear cusp is removed, as in Eq.~(\ref{gradME}), and their result
agrees with Eq.~(\ref{rho3}) summed over the electrons.

\subsubsection{\texorpdfstring{Complete $f_4$}{Complete f4}}
We now add up the soft part, Eq.~(\ref{f4Lsplit}) with Eq.~(\ref{r6eps}), the mixed-scale parts $f^{{\rm mix},W}_4$ and
$f^{{\rm mix},\partial}_4$, and the four-loop hard part $f^{\rm hard}_4$. All poles cancel, and with Eq.~(\ref{pdps}) we
arrive at the regulator-free forms of $f_{4l}$ and $f_4$ of Eqs.~(\ref{res4l}) and (\ref{res4}). For instance, the constant multiplying
$\beta^2\mu^2(e_ae_b)^3\langle4\pi\delta^3(r)\rangle$ collects $\frac{55}{18}$ from Eq.~(\ref{r6eps}) and $-\frac{67}{36}+\zeta(3)$ from Eq.~(\ref{f4H}),
which add up to $\frac{43}{36}+\zeta(3)$. Likewise, the constant multiplying $\beta^2e_ae_b\,4\pi\langle\psi_1^i|\psi_1^i\rangle$ collects $\frac54$
from Eq.~(\ref{r6eps}) and $-\frac16$ from Eq.~(\ref{f4mixD}), which give the $\frac{13}{12}$ of Eq.~(\ref{res4}).

\subsection{\texorpdfstring{$f_{9/2}$}{f9/2}}\label{sec:f92}
Like $f_{7/2}$, the coefficient $f_{9/2}$ multiplies a half-integer power of $1/k$. It therefore receives no soft-scale contribution,
and each structure evaluated below turns out to be finite by itself.
We proceed in two steps. First, we evaluate the mixed- and hard-scale terms that are already present for an isolated pair, as in the hydrogen atom. We then turn to three contributions that require the presence of other particles. These are the Taylor terms of $W$, which describe how the potential of the other particles varies across the pair, the cross terms with the contributions of the other pairs to $\vO$, and the double-hard contribution, in which three particles coalesce.

By power counting, the structures with $n_V+2n_W+n_\partial=4$, including the Taylor terms of $W$, require the soft wave function up to the fourth order in $r$.
We expand $W$ around $\vec r=0$, $W=W_0+r^iW_1^i+r^ir^jW_2^{ij}+\ldots$, with $W_1^i\equiv\nabla^iW|_{\vec r=0}$ and $W_2^{ij}\equiv\frac12\nabla^i\nabla^jW|_{\vec r=0}$.
The equation $\big(\frac{p^2}{2\mu}+W\big)\Psi_s=0$ then extends Eq.~(\ref{psisoft}) to
\begin{align}
	\Psi_s ={}& \psi_0 + r^i\psi_1^i + r^2\psi_2 + r^ir^j\psi_2^{ij} + r^2r^i\psi_3^i + r^4\psi_4 + \ldots, \nonumber\\
	\psi_3^i ={}& \frac{\mu}{d+2}\,\big(W_0\,\psi_1^i + W_1^i\,\psi_0\big), \nonumber\\
	\psi_4 ={}& \frac{\mu}{2(d+2)}\Big[W_0\,\psi_2 + \frac1d\,\big(W_1^i\,\psi_1^i + W_2^{ii}\,\psi_0\big)\Big].
	\label{psisoft4}
\end{align}
The traceless $D$-wave coefficient $\psi_2^{ij}$, like $\psi_1^i$, is not fixed by this local equation. We omit the third- and fourth-order
terms with higher angular momenta, since at this order no tensor of matching rank is available to form a rotational scalar with them.
At a three-particle coalescence the derivatives of $W$ in Eq.~(\ref{psisoft4}) are understood as distributions in the remaining coordinates, as in Eq.~(\ref{contact92}).
In the matrix elements with $\psi_0$, the term $W_0\psi_2$ gives $\langle\psi_0|W_0\,\psi_2\rangle=(\mu/d)\,\|W_0\psi_0\|^2$ by Eq.~(\ref{psisoft}),
as in the definition of $\langle4\pi\delta^3(r_{ab})\,W_{ab}^2\rangle$ in Sec.~\ref{sec:coeffs}.

\subsubsection{Mixed scale}
Two insertions of $W_0$, $(n_V,n_W,n_\partial)=(0,2,0)$, give the one-loop terms
\begingroup\noalignshift
\begin{align}
	f^{WW}_{9/2} ={}& \mbox{$\displaystyle\medmuskip=1mu\thinmuskip=1mu (\mathcal{C}_{0,2}[\psi_0]+2\mathcal{C}_{0,1}[\psi_0,\psi_2]+\mathcal{C}_0[\psi_2]+2\mathcal{C}_0[\psi_0,\psi_4])k^{5/2}$} \nonumber\\*
	={}& -2\,(4\pi)\,\mu^3\beta^2\big\langle4\pi\delta^d(r)\,W^2\big\rangle\,k^{5/2}\,\frac{J}{m^6} \nonumber\\
	&\times\bigg[\frac{(d-4)(d-6)}{2} - \frac{4(d-2)(d-6)}{d} \nonumber\\
	&+ \frac{4(d-2)^2}{d^2} + \frac{8(d-2)(d-4)}{d(d+2)}\bigg] \nonumber\\*
	={}& \Big(\frac32+4+\frac49-\frac{8}{15}\Big)\frac{\beta^2\mu^2}{(2\mu)^{3/2}}\,\big\langle4\pi\delta^3(r)\,W^2\big\rangle,
\end{align}
\endgroup
where we keep only the term $W_0\psi_2$ of $\psi_4$. The other terms of $\psi_4$ enter the Taylor terms of $W$ below.
One insertion of $W_0$ together with two derivatives, $(0,1,2)$, gives
\begin{align}
	f^{W\partial}_{9/2} ={}& \big(\mathcal{C}_{0,1}[\psi_1] + 2\,\mathcal{C}_0[\psi_1,\psi_3]\big)\,k^{5/2} \nonumber\\
	={}& -2\,(4\pi)\,\mu^2\beta^2\,4\pi\big\langle\psi_1^i\big|W_0\big|\psi_1^i\big\rangle\,k^{5/2}\,\frac{J}{m^6} \nonumber\\
	&\times\Big[(6-d) + \frac{4(d-2)}{d}\Big] \nonumber\\
	={}& \Big(3+\frac43\Big)\frac{\beta^2\mu}{(2\mu)^{3/2}}\,4\pi\big\langle\psi_1^i\big|W_0\big|\psi_1^i\big\rangle,
	\label{f92WD}
\end{align}
where, again, we keep only the term $W_0\psi_1^i$ of $\psi_3^i$, and where
$4\pi\langle\psi_1^i|W_0|\psi_1^i\rangle=\langle\vec p\,4\pi\delta^3(r)\,W\,\vec p\rangle+O(\epsilon)$ in analogy with Eq.~(\ref{pdps}).
The $D$-wave component, with four derivatives, $(0,0,4)$, contributes
\begin{align}
	f^{D}_{9/2} ={}& \mathcal{C}_0[\psi_2^{ij}]\,k^{5/2} \nonumber\\
	={}& -\frac{8}{d}\,(4\pi)\,\mu\beta^2\big\langle p^ip^j\,4\pi\delta^d(r)\,p^ip^j\big\rangle_D\,k^{5/2}\,\frac{J}{m^6} \nonumber\\
	={}& \frac43\,\frac{\beta^2}{(2\mu)^{3/2}}\,\big\langle p^ip^j\,4\pi\delta^3(r)\,p^ip^j\big\rangle_D.
\end{align}

The structure $(2,1,0)$ has two parts, the chains with two Coulomb exchanges and one insertion of $W_0$ between the states $\psi_0$, and the
chains of $f^V_{7/2}$ between the states $\psi_0$ and $\psi_2$,
\begin{align}
	f^{VW}_{9/2} = \big(\mathcal{C}_{2,1}[\psi_0] + 2\,\mathcal{C}_2[\psi_0,\psi_2]\big)\,k^{5/2}.
	\label{f92VWch}
\end{align}
The simpler structure $(2,0,2)$ consists of the chains of $f^V_{7/2}$ between the states $\psi_1$.
As for $f_{7/2}$, the integrals of both structures belong to the three-loop vacuum families with one to three massive lines and reduce to the five master
integrals of Fig.~\ref{fig:mi3loop}. The structure $(2,1,0)$ turns out to be proportional to $f^V_{7/2}$ of Eq.~(\ref{f72V}). It follows from $f^V_{7/2}$ by the replacement
\begin{equation}
	\big\langle4\pi\delta^d(r)\big\rangle \to \frac{3d^2-16d+8}{2d}\,\big\langle4\pi\delta^d(r)\,W\big\rangle,
\end{equation}
and since $f^V_{7/2}$ is finite, we can set $d=3$ in the prefactor, which becomes $-13/6$. The structure $(2,0,2)$ gives
\begin{align}
	f^{V\partial}_{9/2} ={}& \mathcal{C}_2[\psi_1]\,k^{5/2} \nonumber\\
	={}& 8\,(4\pi)^3\mu^3\beta^2(e_ae_b)^2\,4\pi\big\langle\psi_1^i\big|\psi_1^i\big\rangle\,k^{5/2} \nonumber\\
	&\times\bigg[\frac{d^4-10d^3+37d^2-44d+20}{16(d-1)\,m^4}\,G_1 \nonumber\\
	&+ \frac{d^4-8d^3+23d^2-24d+12}{2(d-3)(d-1)\,d\,m^6}\,JK_1 \nonumber\\
	&- \frac{9d^4-66d^3+155d^2-134d+48}{6(d-4)(d-3)(d-1)\,m^6}\,I_1 \nonumber\\
	&+ \frac{9d^3-83d^2+266d-288}{12(d-3)(d-2)(d-1)\,m^6}\,I_2 \nonumber\\*
	&+ \frac{d^4-9d^3+32d^2-56d+48}{4(d-3)^2(d-1)\,d\,m^8}\,J^3\bigg].
\end{align}
The poles of the individual terms cancel, and in the limit $d\to3$ we obtain
\begin{align}
	f^{VW}_{9/2} &= \frac{13\,(7+\pi^2)}{9}\,\frac{\beta^2\mu^3(e_ae_b)^2}{(2\mu)^{3/2}}\,\big\langle4\pi\delta^3(r)\,W\big\rangle, \nonumber\\
	f^{V\partial}_{9/2} &= \frac{6+\pi^2}{3}\,\frac{\beta^2\mu^2(e_ae_b)^2}{(2\mu)^{3/2}}\,4\pi\big\langle\psi_1^i\big|\psi_1^i\big\rangle.
\end{align}

\subsubsection{Hard scale}
The hard-scale part has four Coulomb exchanges, $(4,0,0)$, and consists of the fifteen chains of Eq.~(\ref{chainV}),
\begin{equation}
f^V_{9/2}=\mathcal{C}_4[\psi_0]\,k^{5/2}.
\end{equation}
These chains lead to five-loop vacuum integrals, which we have not evaluated. Since the soft scale does not contribute at this order and all other
structures are finite, this structure is finite as well and contains no $\ln k$. Its contribution has the form
$f^V_{9/2}=c_V\,\beta^2\mu^4(e_ae_b)^4\langle4\pi\delta^3(r)\rangle/(2\mu)^{3/2}$, where $c_V$ is a pure number that does not depend on the masses,
the charges, or the state. A single known case is therefore enough to fix it, and we take it from the exact expansion of $f(k)$ for the
$1S$ state of hydrogen [Eq.~(\ref{cvmatch}) of Sec.~\ref{sec:hydrogen}],
\begin{align}
	c_V = \frac{32}{15} + \frac{7\pi^2}{9} - \frac{\pi^4}{45}.
	\label{cvhydrogen}
\end{align}

\subsubsection{\texorpdfstring{Taylor terms of $W$}{Taylor terms of W}}
For a single pair, $W=-E$ is a constant. Once other particles are present, $W$ depends on $\vec r$ through $V_{ac}$ and $V_{bc}$, and its Taylor
coefficients $W_1^i$ and $W_2^{ij}$ are the field of the other particles and its gradient at $\vec r=0$. In the power counting of
Sec.~\ref{sec:powercounting}, a term of the order $r^n$ in $W$ counts like an insertion of $W$ with $n$ derivatives. The Taylor terms
thus belong to the same structure $(0,1,2)$ as $f^{W\partial}_{9/2}$, except that one or both derivatives now act on $W$ rather than on the
wave function. Like the other one-loop terms, they reduce to the tadpole $J$.
The linear term is odd in $\vec r$, so it contributes only together with $\psi_1$. It enters through the resolvent and through the terms
$W_1^i\psi_0$ of $\psi_3^i$ and $W_1^i\psi_1^i$ of $\psi_4$ in Eq.~(\ref{psisoft4}),
\begin{align}
	f^{W_1}_{9/2} ={}& \Big[-\langle\psi_1|\vO G_k\,r^iW_1^i\,G_k\vO|\psi_0\rangle \nonumber\\
	&+ \langle\psi_1|\vO G_k\vO|\psi_3\rangle + \langle\psi_4|\vO G_k\vO|\psi_0\rangle + {\rm c.c.}\Big]\,k^{5/2} \nonumber\\
	={}& -4\,(4\pi)\,\mu^2\beta^2\,{\rm Re}\,4\pi\langle\psi_1^i|W_1^i|\psi_0\rangle\,k^{5/2}\,\frac{J}{m^6} \nonumber\\
	&\times\bigg[\frac{(6-d)(3d-4)}{2d} + \frac{2(d-2)}{d} + \frac{4(d-2)(d-4)}{d(d+2)}\bigg] \nonumber\\*
	={}& 2\,\Big(\frac52+\frac23-\frac{4}{15}\Big)\frac{\beta^2\mu}{(2\mu)^{3/2}} {\rm Re}\,4\pi\langle\psi_1^i|W_1^i|\psi_0\rangle,
	\label{f92W1}
\end{align}
where ${\rm Re}\,4\pi\langle\psi_1^i|W_1^i|\psi_0\rangle={\rm Re}\langle\vec\nabla\Psi|4\pi\delta^3(r)(\vec\nabla W)|\Psi\rangle$, because the gradient of the
cusp averages to zero over the directions. This is the term $\frac{29}{5}$ of Eq.~(\ref{res92}). Between two states $\psi_0$, only the trace of
the quadratic term survives the angular integration. It enters through the resolvent and through the term $W_2^{ii}\psi_0$ of $\psi_4$,
\begin{align}
	f^{W_2}_{9/2} ={}& \Big[-\langle\psi_0|\vO G_k\,r^ir^jW_2^{ij}\,G_k\vO|\psi_0\rangle \nonumber\\
	&+ 2\langle\psi_0|\vO G_k\vO|\psi_4\rangle\Big]\,k^{5/2} \nonumber\\
	={}& -2\,(4\pi)\,\mu^2\beta^2\big\langle4\pi\delta^d(r)\,W_2^{ii}\big\rangle\,k^{5/2}\,\frac{J}{m^6} \nonumber\\
	&\times\bigg[\frac{(6-d)(d-2)(d+8)}{6d} + \frac{8(d-2)(d-4)}{d(d+2)}\bigg] \nonumber\\
	={}& \Big(\frac{11}{6}-\frac{8}{15}\Big)\frac{\beta^2\mu}{(2\mu)^{3/2}}\,\big\langle4\pi\delta^3(r)\,W_2^{ii}\big\rangle.
	\label{f92W2}
\end{align}
With $W_2^{ii}=\frac12\nabla^2W$, this gives the term $\frac{13}{20}$ of Eq.~(\ref{res92}).

\subsubsection{Cross terms with the other pairs}
For a single pair, $\vO=\vO_{ab}$. With other particles present, the other pairs add the term $\vO'\equiv\vO-\vO_{ab}$,
which is smooth at $\vec r=0$ when the other particles are separated from the pair. In the hard region of the pair $(a,b)$, the cross terms $\langle\vO_{ab}\,(H-E+k)^{-1}\vO'\rangle$ therefore contain
$\vO'$ only as a soft factor, which we expand as $\vO'=\vO'_0+r^i\,\nabla^i\vO'|_{\vec r=0}+\ldots$ (Sec.~\ref{sec:powercounting}). To make the
momentum hard, one Coulomb exchange of the pair is needed. It can stand in the hard tail of the bra, in the resolvent, or in the hard tail of the ket.
Together with the mirror terms, this gives one-loop terms, which again reduce to the tadpole $J$,
\begin{align}
	f^{\vO'}_{9/2} ={}& \Big[\langle\Psi_s|VG_0\vO G_k\vO'|\Psi_s\rangle - \langle\Psi_s|\vO G_kVG_k\vO'|\Psi_s\rangle \nonumber\\
	&+ \langle\Psi_s|\vO G_k\vO'G_0V|\Psi_s\rangle + (\vO\leftrightarrow\vO')\Big]\,k^{5/2} \nonumber\\
	={}& -2\,(4\pi)\,\mu^2\beta\,e_ae_b\,k^{5/2}\,\frac{J}{m^6} \nonumber\\
	&\times\bigg\{\Big[4\pi\langle\psi_1^i|{\cal O}'^{\,i}_0|\psi_0\rangle+{\rm c.c.}\Big]\Big[-\frac4d + 2 - \frac{2(d-2)}{d}\Big] \nonumber\\
	&+ \big\langle4\pi\delta^d(r)\,\vec\nabla\cdot\vO'\big\rangle\Big[-\frac8d + \frac8d - \frac8d\Big]\bigg\} \nonumber\\
	={}& -\frac83\,\frac{\beta\mu\,e_ae_b}{(2\mu)^{3/2}}\,\big\langle4\pi\delta^3(r)\,\vec\nabla\cdot\vO'\big\rangle,
	\label{f92X}
\end{align}
where the three terms in each square bracket, each including the term with $\vO$ and $\vO'$ exchanged, correspond to these three positions of $V$. In the first bracket they are the coefficients of $4\pi\langle\psi_1^i|{\cal O}'^{\,i}_0|\psi_0\rangle$, whose complex conjugate has them in reverse order.
The constant term $\vO'_0$ can contribute only together with $\psi_1$, and its three terms cancel for any $d$. Of the linear term, only the
trace, $r^j\,\vec\nabla\cdot\vO'/d$, survives the angular integration between two states $\psi_0$. It gives the term $-\frac83$ of Eq.~(\ref{res92}).

\subsubsection{Double-hard region}\label{sec:doublehard}
When three particles $a$, $b$, and $c$ coalesce, two relative momenta can be hard at the same time, and two different mass scales appear
(see Appendix~\ref{sec:massscales}). At the order $k^{-9/2}$, this double-hard region enters through chains with three vertices, one on each of the
pairs $(a,b)$, $(a,c)$, and $(b,c)$. Two of the vertices are the operators $\vO$ of two pairs $x$ and $y$, and the third is a Coulomb exchange $V_z$
of the remaining pair $z$, placed in the hard tail of the bra, in the resolvent, or in the hard tail of the ket,
\begin{align}
	f^{\rm DH}_{9/2} ={}& \sum_{a<b<c}\,\sum_{x\neq y}\big\langle\psi_{00}\big|\big(V_zG_0\vO_xG_k\vO_y - \vO_xG_kV_zG_k\vO_y \nonumber\\
	&+ \vO_xG_k\vO_yG_0V_z\big)\big|\psi_{00}\big\rangle\,k^{5/2},
	\label{f92DHch}
\end{align}
where the sum runs over the ordered pairs $(x,y)$ of different pairs, and $z$ is the remaining pair. The state $\psi_{00}\equiv\Psi|_{\vec r_{ab}=\vec r_{ac}=0}$ is $\Psi$ at the point where
the three particles coalesce, as a function of the remaining coordinates. It plays the role that $\psi_0=\Psi|_{\vec r=0}$ plays for a single pair.
Integrating $|\psi_{00}|^2$ over the remaining coordinates gives $\langle\delta^3(r_{ab})\,\delta^3(r_{ac})\rangle$. A single loop
momentum $\vec q$ is left, and between successive vertices it is carried by a single pair $(i,j)$, so that $G_0=-2\mu_{ij}/q^2$ and $G_k=2\mu_{ij}/(q^2+m_{ij}^2)$
with $m_{ij}\equiv\sqrt{2\mu_{ij}k}$ (Appendix~\ref{sec:massscales}). For the Coulomb
exchange $V_{ab}$, the six chains reduce to the one-loop tadpoles $T(\lambda_1,\lambda_2)$ of Appendix~\ref{sec:masters}, with the masses
$m_{ac}$ and $m_{bc}$ indicated by a subscript,
\begin{align}
	f^{\rm DH}_{9/2}\big|_{V_{ab}} ={}& -8\,(4\pi)\,\beta_{ac}\beta_{bc}\,e_ae_b\,\big\langle4\pi\delta^d(r_{ab})\,4\pi\delta^d(r_{ac})\big\rangle \nonumber\\
	&\times\bigg[\mu_{ab}\mu_{bc}\,T_{bc}(1,3) + \mu_{ab}\mu_{ac}\,T_{ac}(1,3) \nonumber\\
	&+ \mu_{ac}\mu_{bc}\,\frac{T_{ac}(1,2)-T_{bc}(1,2)}{m_{bc}^2-m_{ac}^2}\bigg]\,k^{5/2} \nonumber\\
	={}& -2\sqrt2\,\eta_c\,\big\langle4\pi\delta^3(r_{ab})\,4\pi\delta^3(r_{ac})\big\rangle,
	\label{f92DHT}
\end{align}
and the Coulomb exchanges $V_{ac}$ and $V_{bc}$ give, in the same way, $\eta_b$ and $\eta_a$ of Eq.~(\ref{res92DH}).
For $m_{ac}=m_{bc}=m$, the divided difference in Eq.~(\ref{f92DHT}) is understood as $-\partial T(1,2)/\partial m^2$, equal to $-3/(8\pi m^5)$ at $d=3$.

One may wonder whether the double-hard contribution double counts the contact terms of $\nabla^2W$ and $\vec\nabla\cdot\vO'$, Eq.~(\ref{contact92}),
since these are also proportional to $\langle\delta^3(r_{ab})\,\delta^3(r_{ac})\rangle$. It does not. In the chains of Eq.~(\ref{f92DHch}), each pair
carries a single vertex. A hard momentum transferred to one pair cannot be returned by the same pair, so these chains have no region in which
only one pair is hard. Conversely, in the single-pair chains with the Taylor terms of $W$ and $\vO'$, two vertices act on the hard pair, while the
third particle meets only one vertex, so the momentum transferred to it stays soft and these chains have no double-hard region. The contact terms
are soft matrix elements and follow from the Gauss law, Eq.~(\ref{contact92}). Finally, the overlap of the double-hard region with the soft one shows up as an infrared
power divergence of the chains in three dimensions (Appendix~\ref{sec:massscales}). It is scaleless and vanishes in dimensional regularization.

\subsubsection{\texorpdfstring{Complete $f_{9/2}$}{Complete f9/2}}
To assemble $f_{9/2}$, we take for each pair $(a,b)$ the mixed-scale contributions $f^{WW}_{9/2}$, $f^{W\partial}_{9/2}$, $f^D_{9/2}$, $f^{VW}_{9/2}$,
and $f^{V\partial}_{9/2}$, the hard-scale contribution $f^V_{9/2}$, the Taylor terms $f^{W_1}_{9/2}$ and $f^{W_2}_{9/2}$, and the cross terms
$f^{\vO'}_{9/2}$, sum them over all pairs, and add the double-hard contribution $f^{\rm DH}_{9/2}$. Each piece is finite, so there are no poles
to cancel. With Eq.~(\ref{pdps}) and its analog for $4\pi\langle\psi_1^i|W_0|\psi_1^i\rangle$ given below Eq.~(\ref{f92WD}), the result is
$f_{9/2}$ of Eq.~(\ref{res92}).

% =====================================================================================================
\section{Check against the exact hydrogenic expansion}\label{sec:hydrogen}
% =====================================================================================================
For two particles with $e_ae_b=-Z$ and reduced mass $\mu$, for example, an electron and a nucleus of charge $Z$ and mass $M$, with $\mu=M/(1+M)$
and $\beta=Z(1+Z/M)$, one has $W=-E=\mu Z^2/(2n^2)$, and the matrix elements entering Eqs.~(\ref{res52})--(\ref{res4})
are
\begin{align}
	\big\langle 4\pi\delta^3(r)\big\rangle &= \frac{4(\mu Z)^3}{n^3}\,\delta_{l0}, \nonumber\\
	\big\langle 4\pi\delta^3(r)\,W\big\rangle &= \frac{2\mu^4Z^5}{n^5}\,\delta_{l0}, \nonumber\\
	\big\langle\vec p\,4\pi\delta^3(r)\,\vec p\big\rangle &= \frac{4(\mu Z)^5(n^2-1)}{3n^5}\,\delta_{l1}.
	\label{hydme}
\end{align}
The last matrix element vanishes for $S$ states, as in the momentum-space definition of Ref.~\cite{Pachucki2006},
whereas Eq.~(A.3f) of Ref.~\cite{Adkins2020} includes the cusp term $\mu^2Z^2\langle4\pi\delta^3(r)\rangle$.
For $f_{9/2}$ one needs in addition
\begin{align}
      \langle 4\pi\delta^3(r)\,W^2\rangle &= \mu^5Z^7\delta_{l0}/n^7,\label{hydW2}\\
      \langle\vec p\,4\pi\delta^3(r)\,W\,\vec p\rangle &= \mu Z^2\langle\vec p\,4\pi\delta^3(r)\,\vec p\rangle/(2n^2),\label{hydpWp}\\
      \langle p^ip^j\,4\pi\delta^3(r)\,p^ip^j\rangle_D &= 2(\mu Z)^7(n^2-1)(n^2-4)\,\frac{\delta_{l2}}{15n^7}.\label{hydD}
\end{align}
The regularized operators of Eqs.~(\ref{r4def}) and (\ref{r6def}) follow by integrating the hydrogenic radial densities with these subtractions.
For $S$ states,
\begin{align}
	\Big\langle\frac{1}{r^4}\Big\rangle &= \frac{4(\mu Z)^4}{n^3}\Big(2L_n-\frac{10}{3}-\frac1n+\frac{1}{3n^2}\Big), \nonumber\\
	\Big\langle\frac{1}{r^6}\Big\rangle &= \frac{4(\mu Z)^6}{9n^5}\Big[(7n^2+5)\,L_n \nonumber\\
	&\quad-\frac{598n^4+105n^3+260n^2+75n-18}{30n^2}\Big],
	\label{hydrS}
\end{align}
and for $P$ states,
\begin{align}
	\Big\langle\frac{1}{r^6}\Big\rangle &= \frac{4(\mu Z)^6}{9n^5}\Big[(n^2-1)\,L_n \nonumber\\
	&\quad-\frac{488n^4+105n^3-548n^2-105n+54}{210n^2}\Big],
	\label{hydrP}
\end{align}
where $L_n\equiv H_n-\ln\frac{n}{2\mu Z}$ and $H_n=\sum_{j=1}^n 1/j$ is the harmonic number. In the remaining cases the operators are finite
without subtractions and take the standard values~\cite{Bockasten1974,Adkins2020}
\begin{align}
	\Big\langle\frac{1}{r^4}\Big\rangle_{l\geq1} &= \frac{16(\mu Z)^4\,(2l-2)!}{n^5\,(2l+3)!}\,\big[3n^2-l(l+1)\big], \nonumber\\
	\Big\langle\frac{1}{r^6}\Big\rangle_{l\geq2} &= \frac{64(\mu Z)^6\,(2l-4)!}{n^7\,(2l+5)!}\,\big\{35n^4-5n^2\big[6l(l+1)-5\big] \nonumber\\
	&\quad+3(l-1)\,l\,(l+1)(l+2)\big\}.
	\label{hydrl}
\end{align}

Since the Hamiltonian $p^2/2\mu-Z/r$ becomes $\mu Z^2$ times that of hydrogen under the rescaling $\vec r\to\vec r/\mu Z$,
the exact $f(k)$ follows from the hydrogenic one, $f^H$, as $f(k)=\beta^2\mu^2 f^H(k/\mu Z^2)$, so that its coefficients are
\begin{align}
	f_\nu &= \beta^2\mu^{\nu+1}Z^{2\nu-2}\big[f_\nu^H - f_{\nu l}^H\ln(\mu Z^2)\big], \nonumber\\
	f_{\nu l} &= \beta^2\mu^{\nu+1}Z^{2\nu-2}f_{\nu l}^H,
	\label{hydscale}
\end{align}
where $f_\nu^H$ and $f_{\nu l}^H$ refer to hydrogen, $\mu=Z=\beta=1$. In Eqs.~(\ref{res72})--(\ref{res92}), $W$ always enters as $\mu W$, which scales as
$(\mu Z)^2$ like $p^2$. With the above matrix elements, Eqs.~(\ref{res52})--(\ref{res92}) reproduce Eq.~(\ref{hydscale}) with symbolic $\mu$ and $Z$
for all states considered below, including the logarithms $\ln(\mu Z^2)$ that arise from $\ln(\mu/2)$ and from the subtraction terms of the regularized
operators. The remaining comparison with the exact expansion thus reduces to hydrogen.
For the ground state of hydrogen, Eq.~(\ref{fkexp}) reads
\begin{align}
	f(k) ={}& 1 - \frac{2}{k} + \frac{4\sqrt2}{k^{3/2}} + \frac{12\ln2 - 4 - 4\ln k}{k^2} \nonumber\\
	&- \frac{\sqrt2\,(21+2\pi^2)}{3\,k^{5/2}} + \frac{18 - 24\ln2 - 4\zeta(3) + 8\ln k}{k^3} \nonumber\\
	&+ \frac{\sqrt2\,(3075+540\pi^2-8\pi^4)}{360\,k^{7/2}} + O\big(k^{-4}\ln k\big),
	\label{f1S}
\end{align}
which agrees with the expansion of the closed-form expression for $f(k)$~\cite{Gavrila1970,Pachucki1993}.
Its coefficient $f_{9/2}$ fixes $c_V$. With the matrix elements of Eqs.~(\ref{hydme})--(\ref{hydpWp}), Eq.~(\ref{res92}) gives
$\sqrt2\,f_{9/2}=2c_V+13(7+\pi^2)/9+487/180$ for the $1S$ state, so that
\begin{align}
	c_V = \frac{f_{9/2}(1S)}{\sqrt2} - \frac{13\,(7+\pi^2)}{18} - \frac{487}{360},
	\label{cvmatch}
\end{align}
and the value of $f_{9/2}(1S)$ in Eq.~(\ref{f1S}) gives Eq.~(\ref{cvhydrogen}).
For an arbitrary state, the Coulomb-Sturmian representation of the Green's function~\cite{Maquet1977} gives $f(k)$ in closed form
as a sum over the channels $L=l\pm1$ of rational functions of $t_n = 1/\sqrt{1+2n^2k}$ and of the Lerch transcendent
$\Phi\big(\xi,1,L+1-n\,t_n\big)$ with $\xi \equiv [(1-t_n)/(1+t_n)]^2$. Its exact expansion for $t_n\to0$ reproduces the coefficients of
Eqs.~(\ref{res52})--(\ref{res92}) for the hydrogenic states, with $c_V$ of Eq.~(\ref{cvhydrogen}) fixed by the $1S$ state~\cite{SM}.
Table~\ref{tab:hyd} gives the coefficients from $f_3$ onwards for arbitrary $n$.
The comparison thus tests the coefficients of $f(k)$, which are defined also for the $P$ and $D$ states, for which ${\cal D}=0$.
Through $f_4$, the $S$ and $P$ states test the three structures of the hard and mixed scales separately.
The $S$ states with different $n$ separate $\langle4\pi\delta^3(r)\rangle$ from $\langle4\pi\delta^3(r)\,W\rangle$, the $P$ states test the
gradient terms, and the $D$ states test the soft scale alone.

\begin{table}[t]
	\caption{Coefficients of Eq.~(\ref{fkexp}) from $f_3$ onwards for the $nS$, $nP$, and $nD$ states of hydrogen, obtained from Eqs.~(\ref{res3})--(\ref{res92})
	with the matrix elements of Eqs.~(\ref{hydme})--(\ref{hydrl}). Here $\Lambda_n\equiv2H_n+\ln(8/n^2)$ with the harmonic number $H_n$, that is, $\Lambda_n=2L_n+\ln2$ at $\mu=Z=1$.
	The $nS$ entry of $f_{9/2}$ contains $c_V$ of Eq.~(\ref{cvhydrogen}). Direct expansion of the exact $f(k)$ reproduces the tabulated coefficients for the states examined in the Supplemental Material~\cite{SM}, with $c_V$ fixed by the $1S$ state. For a hydrogenlike atom, the coefficients follow the rescaling relations given by Eq.~(\ref{hydscale}), for example, $f_{9/2}=\beta^2\mu^{11/2}Z^7f_{9/2}^H$.}
	\label{tab:hyd}
	\renewcommand{\arraystretch}{2.5}
	\setlength{\tabcolsep}{0pt}
	\footnotesize\medmuskip=2mu
	\begin{tabular*}{\columnwidth}{@{\extracolsep{\fill}}l@{\hspace{2mm}}l@{\hspace{2mm}}l@{}}
		\hline\hline
		$nS$ & $f_3$ & $\dfrac{4}{n^3}\Big(\Lambda_n-\dfrac73-\dfrac1n+\dfrac{1}{3n^2}\Big)$ \Tstrut\\
		& $\sqrt2\,f_{7/2}$ & $-\dfrac{4}{3n^3}\Big(7+\pi^2+\dfrac{7}{2n^2}\Big)$ \\
		& $f_{4l}$ & $\dfrac{2(7n^2+5)}{3n^5}$ \\
		& $f_4$ & $-f_{4l}\Lambda_n-\dfrac{4\zeta(3)}{n^3}+\dfrac{327n^4+70n^3+75n^2+50n-12}{15n^7}$ \\
		& $\sqrt2\,f_{9/2}$ & $\dfrac{2}{n^3}\left[c_V+\dfrac{13(7+\pi^2)}{18n^2}+\dfrac{487}{360n^4}\right]$ \Bstrut\\[2pt]
		\hline
		$nP$ & $f_3$ & $\dfrac{2(3n^2-2)}{15n^5}$ \Tstrut\\
		& $\sqrt2\,f_{7/2}$ & $-\dfrac{4(n^2-1)}{3n^5}$ \\
		& $f_{4l}$ & $\dfrac{2(n^2-1)}{3n^5}$ \\
		& $f_4$ & $-f_{4l}\Lambda_n+\dfrac{521n^4+210n^3-641n^2-210n+108}{315n^7}$ \\
		& $\sqrt2\,f_{9/2}$ & $\dfrac{(n^2-1)(12n^2+13)}{9n^7}+\dfrac{2\pi^2(n^2-1)}{9n^5}$ \Bstrut\\[2pt]
		\hline
		$nD$ & $f_3$ & $\dfrac{2(n^2-2)}{105n^5}$ \Tstrut\\
		& $f_{7/2}$, $f_{4l}$ & $0$ \\
		& $f_4$ & $-\dfrac{35n^4-155n^2+72}{1890n^7}$ \\
		& $\sqrt2\,f_{9/2}$ & $\dfrac{4(n^2-1)(n^2-4)}{45n^7}$ \Bstrut\\
		\hline\hline
	\end{tabular*}
\end{table}

At order $k^{-9/2}$, the hydrogenic states distinguish all six matrix elements of Eq.~(\ref{res92}) that survive for an isolated pair.
The $nD$ states isolate the traceless second derivative of the wave function at the origin.
For the $nP$ states only the two momentum matrix elements survive, and their ratio, $W=-E$, varies with $n$.
For the $nS$ states, for which $\psi_1^i$ and $\psi_2^{ij}$ vanish, $f_{9/2}/\langle4\pi\delta^3(r)\rangle$ is quadratic in $W$, and with $c_V$
fixed by the $1S$ state the $S$ states with $n>1$ test the coefficients of $W$ and $W^2$.
For $l\geq3$ all contact matrix elements vanish, and through $f_{9/2}$ only $f_1=1/n^2$, $f_3=\langle1/r^4\rangle$, and $f_4=-3\langle1/r^6\rangle$
remain, with the values of Eq.~(\ref{hydrl}). The same result follows from directly expanding $\ft(k)$ of Eq.~(\ref{ftilde}) in $1/k$, because $(H-E)\,\vO\Psi$
is then square integrable, so these states provide no further test of the hard- and mixed-scale terms.
For an isolated pair $W$ is constant and $\vO'=0$. The terms containing derivatives of $W$, the cross terms between different pairs,
and the three-particle contact therefore lie outside the scope of the hydrogenic check.

% =====================================================================================================
\section{Discussion}\label{sec:discussion}
% =====================================================================================================
The coefficients $f_{5/2}$, $f_{3l}$, and $f_3$ coincide with the general few-body formula of Korobov~\cite{Korobov2012,Korobov2012err}. In the BO limit they
also agree with the coefficients $C_1$ and $C_2$ of Forrey and Hill~\cite{ForreyHill1993}, and with their $C_3$ up to the regularization of
$\langle 1/r^4\rangle$ and the contribution of the lower-lying states, which Forrey and Hill exclude from the expanded function (see Appendix~\ref{sec:FH}).
In the BO limit, our $f_{7/2}$ reduces to their $C_4$ [Eq.~(3.5) of Ref.~\cite{ForreyHill1993}], which they express through the electron-nucleus density
projected onto the $S$ and $P$ waves (Appendix~\ref{sec:FH}). Beyond the hydrogenic case, $f_{4l}$, $f_4$, $f_{9/2}$, and the finite-mass $f_{7/2}$ have not been derived before.
The two- and three-photon forward-scattering amplitudes that Yang {\it et al.}~\cite{Yang2025} used for the terms up to $f_3$ are our one- and two-loop
hard-scale chains. Beyond $f_3$, amplitudes with more photons are needed but not sufficient, because the mixed-scale terms with $W$ and with the gradient
of the wave function also contribute.

From the practitioner's point of view all coefficients are expectation values in the reference state $\Psi$ alone, which can be computed together with the
Bethe logarithm. Up to $f_3$ they require $\langle\delta^3(r_{ab})\rangle$, which also enters ${\cal D}$, and $\langle 1/r_{ab}^4\rangle$ with the corresponding
cross terms. The coefficients $f_{7/2}$ and $f_{4l}$ add the contact matrix elements $\langle\delta^3(r_{ab})\,W_{ab}\rangle$ and
$\langle\vec p_{ab}\,\delta^3(r_{ab})\,\vec p_{ab}\rangle$, related to those evaluated for higher-order QED corrections to helium~\cite{Pachucki2006},
and $f_4$ adds the regularized $\langle 1/r_{ab}^6\rangle$ and, for pairs sharing a particle, the cross terms of Eq.~(\ref{res4}). The coefficient $f_{9/2}$
adds contact matrix elements with $W_{ab}^2$ and with derivatives of $\Psi$ and $W_{ab}$, together with the three-particle contact density
$\langle\delta^3(r_{ab})\,\delta^3(r_{ac})\rangle$. This density enters $f_4$ already as a recoil term, but only from $f_{9/2}$ on does it survive
in the BO approximation, where it becomes $\langle\delta^3(r_{aX})\,\delta^3(r_{bX})\rangle$.

For Gaussian basis sets, which do not satisfy the cusp conditions, the singular matrix elements require the regularization techniques used for the relativistic and QED corrections.
The spherically averaged pair density of a finite Gaussian expansion lacks the odd powers of $r_{ab}$ in Eq.~(\ref{rho3}),
so that Eqs.~(\ref{r4def}) and (\ref{r6def}) in general diverge for $r_0\to0$ at fixed basis size.
In such a basis, the part of $\Psi$ even in $\vec r_{ab}$ has no gradient at $\vec r_{ab}=0$, so a direct evaluation of $\langle\vec p_{ab}\,\delta^3(r_{ab})\,\vec p_{ab}\rangle$
approximates the square of the direction average of Eq.~(\ref{gradME}).
The matrix elements $\langle\delta^3(r_{ab})\rangle$ and $\langle 1/r_{ab}^4\rangle$ needed through $f_3$ can be evaluated to high accuracy using the regularization techniques
of Ref.~\cite{Silkowski2023}. Because Gaussian expansions lack the Coulomb cusp, the evaluation of some matrix elements of the new coefficients, in particular $\langle 1/r_{ab}^6\rangle$, still requires careful analysis.

With $f_{7/2}$, $f_{4l}$, $f_4$, and $f_{9/2}$ known, the first coefficients that have to be fitted are those of the order $k^{-5}$, multiplied
by powers of $\ln k$.
Up to the order $k^{-9/2}$, the expansion contains only single logarithms of $k$, and only at integer powers of $1/k$. By the cutoff argument of
Sec.~\ref{sec:f4}, $\ln k$ appears only together with the $\ln r_0$ of the soft matrix elements. Near the coalescence point of two particles the wave
function has the form $F+r_{ab}\,G$ with $F$ and $G$ analytic~\cite{Kato1957,Fournais2009}, so the pair density contains no logarithms, and each soft
matrix element contains at most a single $\ln r_0$. The soft scale does not contribute at half-integer powers. This holds to all orders as long as only pairs of
particles coalesce, as for hydrogenlike ions or for one-electron molecules in the BO approximation, in agreement with the single logarithm in the expansion
of the exact hydrogenic $f(k)$. At the coalescence of three particles, however, the wave function contains the logarithmic terms $R^n\ln^jR$ with $j\leq n/2$
of the Fock expansion, starting with $R^2\ln R$~\cite{Fock1954,Morgan1986}, where $R$ is the hyperradius of the three particles. Beyond the order $k^{-9/2}$,
they are expected to lead to logarithms at half-integer powers of $1/k$ from the double-hard region and, together with the logarithmic divergences of the soft matrix elements
at this point, to higher powers of $\ln k$, such as $k^{-n}\ln^2k$.

In a separate paper, we intend to examine how the new coefficients affect the convergence of the Bethe-logarithm integral in numerical calculations of few-body Coulomb systems.

% =====================================================================================================
\section{Conclusions}
% =====================================================================================================
We have obtained the large-$k$ expansion of $f(k)/k$ through order $k^{-9/2}$ for nonrelativistic Coulomb systems with arbitrary masses and charges.
The logarithmic divergence of the soft
matrix element of $1/r^6$ fixes the $k^{-4}\ln k$ coefficient, and its finite part combines with hard- and mixed-scale terms to give the $k^{-4}$ coefficient.
At order $k^{-9/2}$ two pairs sharing a particle can carry hard momenta simultaneously. Their contribution is proportional to the three-particle contact
density and survives in the BO limit, where this density becomes the two-electron density at a nucleus.
The exact expansions for excited hydrogenic $S$, $P$, and $D$ states test all terms that survive for an isolated pair, with $c_V$ fixed by the $1S$ state.

With $f_{7/2}$ for arbitrary masses and the new coefficients $f_{4l}$, $f_4$, and $f_{9/2}$ available, the first unknown contribution to the integral above a photon-energy cutoff $K$
is of order $K^{-3}$ up to logarithmic terms, instead of $K^{-3/2}$ when the expansion is truncated after $f_3$. The
coefficients retain the full mass dependence and therefore apply directly to nonadiabatic (non-BO) calculations of
light molecules, such as H$_2^+$ and HD$^+$~\cite{Korobov2004,Korobov2012,KorobovZhong2012} and the isotopologues of H$_2$~\cite{Puchalski2019,Puchalski2019iso}.

The method can be extended to higher orders. At the order $k^{-5}$ the soft scale contributes again, and the hard and mixed scales require
single-scale integrals of up to six loops and double-hard contributions beyond one loop. A direct evaluation of the five-loop structure $(4,0,0)$ would also provide an independent value of $c_V$.

More importantly, the techniques presented here can also be applied to derive asymptotics of other Bethe-type logarithms, such as
the relativistic corrections to the Bethe logarithm~\cite{Korobov2013,Yerokhin2018,Patkos2021}, its electric-field derivatives in the
QED correction to the polarizability~\cite{Puchalski2020}, and the magnetically perturbed Bethe logarithms of the nuclear magnetic
shielding~\cite{Wehrli2021,Wehrli2022}.

\begin{acknowledgments}
The author acknowledges fruitful discussions with Prof.~Krzysztof Pachucki.
This work was supported by the National Science Center, Poland, Grant Nos.~2019/34/E/ST4/00451 and 2024/55/B/ST2/01038.
The author declares no conflict of interest.
\end{acknowledgments}

\section*{Data availability}
The analytic coefficients are given in Eqs.~(\ref{res52})--(\ref{res92DH}), and the hydrogenic benchmark coefficients are listed in Table~\ref{tab:hyd}.
The scripts of the reduction and of the hydrogenic checks, with their output, are given in the Supplemental Material~\cite{SM}.

\section*{AI Use Disclosure}
The author used Anthropic Claude Opus 5.5 and OpenAI Codex v0.170.0 for symbolic and numerical checks and cross-checks of the derivation, including those in the Supplemental Material~\cite{SM}.
The author takes full responsibility for the content of the paper.

\appendix
% =====================================================================================================
\section{Coalescence expansion and the pair density}\label{sec:cusp}
% =====================================================================================================
\subsection{Expansion of the wave function}\label{sec:cusp3}
We consider the region of configuration space where particles $a$ and $b$ are close to each other, while all other particles are separated from them and from each other~\cite{PackBrown1966,Tew2008}. In terms of the center-of-mass coordinate
$\vec R_{ab} = (m_a \vec r_a + m_b \vec r_b)/(m_a + m_b)$ of the pair and the relative coordinate $\vec r_{ab} = \vec r_a - \vec r_b$, the kinetic energy is
\begin{align}
	T = -\frac{\nabla_{\vec R_{ab}}^2}{2(m_a+m_b)}-\frac{\nabla_{\vec r_{ab}}^2}{2\mu_{ab}}-\sum_{c\neq a,b}\frac{\nabla_c^2}{2m_c},
\end{align}
and the Schr\"odinger equation takes the form
\begin{align}
	\Big[-\frac{\nabla^2_{\vec r}}{2\mu} + e_a e_b\Big[\frac1r\Big]_\epsilon + W\Big]\Psi = 0,
\end{align}
where $\mu\equiv\mu_{ab}$, $\vec r\equiv\vec r_{ab}$, and $W$ is the operator of Eq.~(\ref{Wdef}), which is regular at $r=0$.

In $d=3-2\epsilon$ dimensions, the Coulomb potential is fixed by the $d$-dimensional Gauss law $\nabla^2[1/r]_\epsilon=-4\pi\delta^d(r)$ (see, for instance, Appendix~A of Ref.~\cite{Pachucki2006}),
which gives
\begin{alignat}{2}
    \Bigl[\frac1r\Bigr]_\epsilon\!
    &=\! C_\epsilon r^{2\epsilon-1}, \quad
    & C_\epsilon\! &=\! \frac{4\pi}{(d-2)\Omega_d}
    \!=\! \pi^{\epsilon-1/2}\Gamma(\tfrac12-\epsilon),
\end{alignat}
with $\Omega_d = 2\pi^{d/2}/\Gamma(d/2)$, so that $C_\epsilon=1$ for $d=3$.
The operator $W$ depends on $\vec r$ only through $V_{ac}$ and $V_{bc}$, linearly to leading order. This linear term mixes the $S$- and
$P$-wave components of $\Psi$, but it affects the spherically averaged density only at the order $r^4$, and we do not need it here.
With $\psi_0$ and $W_0$ as in Sec.~\ref{sec:method}, using
$\nabla^2 r^\alpha = \alpha(\alpha+d-2)\,r^{\alpha-2}$ and $\nabla^2 (r^i r^\alpha) = \alpha(\alpha+d)\,r^i r^{\alpha-2}$, and requiring the
Schr\"odinger equation to hold order by order in $r$, we find the $S$- and $P$-wave components
\begin{align}
	\Psi_S ={}& \big[1 + A_1 r^{1+2\epsilon} + A_2 r^{2+4\epsilon} + A_3 r^{3+6\epsilon} \nonumber\\
	&+ B_2 r^2 + B_3 r^{3+2\epsilon} + \ldots\big]\,\psi_0, \nonumber\\
	\Psi_P ={}& r^i\psi_1^i\,\big[1 + D_1 r^{1+2\epsilon} + \ldots\big],
	\label{cuspd}
\end{align}
with $\kappa \equiv 2\mu e_ae_b C_\epsilon$ and
\begin{align}
	A_1 &= \frac{\kappa}{2(1+2\epsilon)}, \quad A_2 = \frac{\kappa A_1}{2(1+2\epsilon)(3+2\epsilon)}, \nonumber\\
	A_3 &= \frac{\kappa A_2}{12(1+2\epsilon)(1+\epsilon)}, \quad D_1 = \frac{\kappa}{4(1+2\epsilon)}, \nonumber\\
	B_2 &= \frac{\mu W_0}{d}, \quad B_3 = \frac{\kappa B_2 + 2\mu W_0 A_1}{4(3+2\epsilon)}.
\end{align}
For $d=3$, the components become
\begin{align}
	\Psi_S &= \psi_0 + \mu e_a e_b\, r\, \psi_0 + \frac{\mu}{3}\big(\mu (e_ae_b)^2 + W_0\big)\psi_0\, r^2 \nonumber\\
	&\quad+ \frac{\mu^2 e_a e_b}{18}\big(\mu(e_ae_b)^2 + 4W_0\big)\psi_0\, r^3 + O(r^4), \label{cuspS}\\
	\Psi_P &= r^i\psi_1^i\,\Big(1 + \frac{\mu e_a e_b}{2}\,r + O(r^2)\Big), \label{cuspP}
\end{align}
where $\psi_1^i$, like $\psi_0$, depends on the remaining coordinates. The first two terms of Eq.~(\ref{cuspS}) are Kato's cusp condition~\cite{Kato1957},
whose $d$-dimensional form was derived for two electrons in Ref.~\cite{Pachucki2006}.
The first-order condition is the same for all states, but the higher-order conditions depend on the state through $W_0$, which can be viewed as a
screened interaction of the coalescing pair with the rest of the system~\cite{Tew2008}.
The $D$-wave component starts at the order $r^2$ and enters the spherically averaged density only at the order $r^4$.
The expansion also separates the soft and hard parts of the wave function. The analytic terms $\psi_0$, $r^i\psi_1^i$, and $B_2r^2\psi_0=r^2\psi_2$ are
the Taylor expansion of the soft-scale wave function, Eq.~(\ref{psisoft}), whereas the nonanalytic terms $r^{n+2l\epsilon}$ with $l\geq1$ come from the
hard tail $\Psi_t$.

Matrix elements with derivatives of $\Psi$ at $\vec r=0$ can be defined by the direction average of the squared derivatives or by the square
of their direction average. For the gradient, the cusp term $\mu e_ae_b\,r\,\psi_0$ of Eq.~(\ref{cuspS}) contributes $\mu e_ae_b\,\psi_0\,\hat n^i$,
which averages to zero, so that in the second line of Eq.~(\ref{gradME}) the two definitions differ by $\mu^2(e_ae_b)^2\langle4\pi\delta^3(r)\,X\rangle$,
whereas the third line, linear in the gradient of $\Psi$, is the same for both.
The first is used in Ref.~\cite{Adkins2020}, and the second in the momentum-space definition of Ref.~\cite{Pachucki2006} and in this work.
The second derivatives of the cusp term, $\mu e_ae_b\,\psi_0\,(\delta^{ij}-\hat n^i\hat n^j)/r$,
grow as $1/r$, so that the average of their square diverges. Their direction average, $\frac23\mu e_ae_b\,\psi_0\,\delta^{ij}/r$, is a pure trace, so the
traceless part of the averaged second derivatives tends to $2\psi_2^{ij}$ for $r\to0$, and its square picks out the $D$-wave coefficient.
The trace is fixed separately. For the soft part, $\nabla^2\Psi_s|_{\vec r=0}=2dB_2\psi_0=2\mu W_0\psi_0$ by the Schr\"odinger equation, whereas
the trace for the full $\Psi$ contains in addition the $1/r$ term and, for $d=3$, the term $2\mu^2(e_ae_b)^2\psi_0$ from $A_2$.
Because $\Psi_t$ contributes to neither $\psi_1^i$ nor $\psi_2^{ij}$, this is also the definition that dimensional regularization gives, as in Eq.~(\ref{pdps}).
For $\Psi$ given as a function of the interparticle distances, the derivatives with respect to the distance $r$ itself average to zero or to a pure trace,
so $\psi_1^i$ and $2\psi_2^{ij}$ are the gradient and the traceless Hessian taken through the other distances alone, with $\nabla^ir_{ac}=(\mu/m_a)\,\hat r_{ac}^i$
and $\nabla^i\nabla^jr_{ac}=(\mu/m_a)^2(\delta^{ij}-\hat r_{ac}^i\hat r_{ac}^j)/r_{ac}$, and the same for $r_{bc}$ with $\mu/m_a$ replaced by $-\mu/m_b$.
The second derivatives of the distances contribute to the traceless part, and explicit angular factors in $\Psi$ are differentiated as well.

\subsection{Pair density and regularized matrix elements}\label{sec:dimreg6}
\subsubsection{Taylor coefficients}
For $d=3$, the spherically averaged pair density,
$\bar\rho_{ab}(r) = \int \frac{{\rm d}\Omega_{\vec r}}{4\pi}\,\langle\Psi|\delta^3(\vec r_{ab}-\vec r)|\Psi\rangle = \rho_0+\rho_1 r+\rho_2 r^2+\rho_3 r^3+O(r^4)$,
has the Taylor coefficients
\begin{align}
	\rho_0 &= \langle \delta^3(r)\rangle, \nonumber\\
	\rho_1 &= 2\mu e_ae_b\,\rho_0, \nonumber\\
	\rho_2 &= \frac{5}{3}\mu^2 (e_ae_b)^2 \rho_0 + \frac{2}{3}\mu\,\langle \delta^3(r)\,W\rangle + \frac{1}{3}\langle \vec p\,\delta^3(r)\,\vec p\rangle, \nonumber\\
	\rho_3 &= \frac{7}{9}\mu^3 (e_ae_b)^3 \rho_0 + \frac{10}{9}\mu^2 e_ae_b\,\langle \delta^3(r)\,W\rangle \nonumber\\
	&\quad+ \frac{1}{3}\mu e_ae_b\,\langle \vec p\,\delta^3(r)\,\vec p\rangle. \label{rho3}
\end{align}
Here $\langle\delta^3(r)\,W\rangle \equiv \int \psi_0^*\, W_0\, \psi_0$ and $\langle \vec p\,\delta^3(r)\,\vec p\rangle = \int\psi_1^{i*}\psi_1^i$, integrated over
the remaining coordinates, as in Eq.~(\ref{gradME}). The terms with $\langle \vec p\,\delta^3(r)\,\vec p\rangle$ come from $\Psi_P$, and all others from $\Psi_S$.
Configurations with a third particle within a distance of the order of $r$ from the pair occupy a volume of the order of $r^3$, and there the
integrand differs from its local expansion by terms of the order of $r$, so they affect $\bar\rho_{ab}$ only beyond the order $r^3$.
Inserted into Eq.~(\ref{r6cut}) and its analog for $1/r^4$, these coefficients give the subtraction terms of Eqs.~(\ref{r4def}) and (\ref{r6def}).
In dimensional regularization, the poles of $\langle[1/r^4]_\epsilon\rangle$ and $\langle[1/r^6]_\epsilon\rangle$ come instead from the
$d$-dimensional terms, as we show below. For use in Appendix~\ref{sec:FH}, we denote the $S$-wave part of $\rho_2$ by
$\rho_2^{(S)} = \frac{5}{3}\mu^2 (e_ae_b)^2 \rho_0 + \frac{2}{3}\mu\,\langle \delta^3(r)\,W\rangle$.

\subsubsection{\texorpdfstring{$\langle[1/r^6]_\epsilon\rangle$ in $d$ dimensions}{<[1/r6]> in d dimensions}}
For $f_4$, we need the soft matrix element $\langle[1/r^6]_\epsilon\rangle$ of the first term of Eq.~(\ref{f4Lsplit}) in $d$
dimensions, because its poles have to cancel those of the hard- and mixed-scale integrals. Away from the origin,
$\big(\nabla^i\nabla^j[1/r]_\epsilon\big)^2 = C_\epsilon^2(d-2)^2 d(d-1)\,r^{-2d}$, which reduces to $6/r^6$ for $d=3$.
We therefore define $[1/r^6]_\epsilon\equiv\frac16\big(\nabla^i\nabla^j[1/r]_\epsilon\big)^2$, with the product of the contact terms dropped.

We evaluate $\langle(\nabla^i\nabla^j[1/r]_\epsilon)^2\rangle=6\langle[1/r^6]_\epsilon\rangle$ and split the integral at a small radius $r_0$. The outer part, $r>r_0$, can be computed in three dimensions. By Eq.~(\ref{r6cut}),
it diverges for $r_0\to0$ as $24\pi\big[\rho_0/(3r_0^3)+\rho_1/(2r_0^2)+\rho_2/r_0-\rho_3\ln r_0\big]$. The inner part, $r<r_0$, we compute
in $d$ dimensions, using the small-$r$ expansion of the spherically averaged density. With the measure $\Omega_d\,r^{d-1}{\rm d}r$ and the common factor
\begin{align}
	\mathcal{N}_d\equiv C_\epsilon^2(d-2)^2 d(d-1)\,\Omega_d \xrightarrow{d\to3} 24\pi,
	\label{Nd}
\end{align}
a term $r^\alpha$ of the density contributes
\begin{align}
	\mathcal{N}_d\int_0^{r_0}{\rm d}r\,r^{\alpha-d-1} = \mathcal{N}_d\,\frac{r_0^{\alpha-d}}{\alpha-d}, \qquad \alpha-d=\alpha-3+2\epsilon,
	\label{rinner}
\end{align}
where, for $\alpha<d$, the integral is understood as its analytic continuation in $d$. For the terms of the orders $r^0$, $r^1$, and $r^2$, $\alpha-d$
stays finite as $\epsilon\to0$, and Eq.~(\ref{rinner}) gives $-24\pi\rho_n\,r_0^{n-3}/(3-n)$. This cancels the corresponding power-law divergence
of the outer part, and no pole arises. Poles come only from the third-order terms, for which $\alpha-d=O(\epsilon)$.

\subsubsection{Third-order terms and poles}
The third-order terms need more care in $d$ dimensions. Each Coulomb insertion $[1/r]_\epsilon=C_\epsilon r^{2\epsilon-1}$ raises the power of $r$
in Eq.~(\ref{cuspd}) by $1+2\epsilon$ rather than by $1$. The third-order term of the density therefore splits into two terms with different exponents,
\begin{align}
	\bar\rho(r) \ni c_3\,r^{3+6\epsilon} + c_1\,r^{3+2\epsilon}.
\end{align}
The first comes from three Coulomb insertions, through $A_3$ and $A_1A_2$. The second comes from a single insertion combined either with $W_0$,
through $B_3$ and $A_1B_2$, or with the gradient $\psi_1$, through $D_1$. With the coefficients listed below Eq.~(\ref{cuspd}) and the angular
average $\psi_1^{i*}\psi_1^i/d$ of $|\hat r^i\psi_1^i|^2$, we find
\begin{align}
	c_3 ={}& 2(A_3+A_1A_2)\,\big\langle\delta^d(r)\big\rangle \nonumber\\
	={}& \frac{(7+6\epsilon)\,\kappa^3}{24(1+\epsilon)(1+2\epsilon)^3(3+2\epsilon)}\,\big\langle\delta^d(r)\big\rangle, \nonumber\\
	c_1 ={}& 2\big\langle\psi_0\big|B_3+A_1B_2\big|\psi_0\big\rangle + \frac{2D_1}{d}\,\big\langle\psi_1^i\big|\psi_1^i\big\rangle \nonumber\\
	={}& \frac{(5+2\epsilon)\,\mu\kappa}{(9-4\epsilon^2)(1+2\epsilon)}\,\big\langle\delta^d(r)\,W\big\rangle \nonumber\\
	&+ \frac{\kappa}{2d\,(1+2\epsilon)}\,\big\langle\psi_1^i\big|\psi_1^i\big\rangle.
	\label{c3c1}
\end{align}
For $\epsilon\to0$, $c_3=\frac79\mu^3(e_ae_b)^3\rho_0$ and $c_1=\frac{10}{9}\mu^2e_ae_b\langle\delta^3(r)\,W\rangle+\frac13\mu e_ae_b\langle\psi_1^i|\psi_1^i\rangle$.
As a check, their sum is $\rho_3$ of Eq.~(\ref{rho3}).

For these two terms, $\alpha-d=8\epsilon$ and $4\epsilon$, and Eq.~(\ref{rinner}) gives (up to $O(\epsilon)$ terms)
\begin{align}
    \mathcal{N}_d\Bigl[
    \frac{c_3r_0^{8\epsilon}}{8\epsilon}
    \!+\!\frac{c_1r_0^{4\epsilon}}{4\epsilon}\Bigr]
    \!={}&\!
    \mathcal{N}_d\Bigl[
    \frac{c_3}{8\epsilon}\!+\!\frac{c_1}{4\epsilon}\Bigr]
    \!+\!24\pi\rho_3\ln r_0.
\end{align}
The logarithm cancels the $-24\pi\rho_3\ln r_0$ of the outer part. Since the terms subtracted in Eq.~(\ref{r6def}) contain $-4\pi\rho_3(\ln r_0+\gamma_E)$ rather than
$-4\pi\rho_3\ln r_0$, what remains of the outer part for $r_0\to0$ is $6\langle1/r^6\rangle-24\pi\rho_3\gamma_E$. Altogether, up to $O(\epsilon)$ terms,
\begin{align}
    \langle(\nabla^i\nabla^j[1/r]_\epsilon)^2\rangle
    \!={}&\!6\langle r^{-6}\rangle
    \!-\!24\pi\rho_3\gamma_E
    \!+\!\mathcal{N}_d\bigl[
    \tfrac{c_3}{8\epsilon}\!+\!\tfrac{c_1}{4\epsilon}\bigr].
    \label{r6poles}
\end{align}
The pole of the $c_3$ term cancels those of the hard-scale integrals with $L=4$ loops, and the pole of the $c_1$ term those of the mixed-scale
integrals with $L=2$ loops (Sec.~\ref{sec:f4}). To arrive at Eq.~(\ref{r6eps}), we pull the factor $[(4\pi)^\epsilon\Gamma(1+\epsilon)]^L$ with the
appropriate $L$ out of each term and expand $\mathcal{N}_d$ and the prefactors of the matrix elements in $c_3$ and $c_1$ in $\epsilon$. The term $-24\pi\rho_3\gamma_E$ then cancels against
the $\gamma_E$ from $\Gamma(1+\epsilon)^L$ and from $C_\epsilon$ and $\Omega_d$.
With these prefactors taken at $\epsilon=0$ and the matrix elements kept in $d$ dimensions, as in Eq.~(\ref{r6eps}), the $c_3$ term becomes $\frac{14}{3}\mu^3(e_ae_b)^3\langle4\pi\delta^d(r)\rangle\big[\frac{1}{8\epsilon}-\frac{55}{42}\big]$, and the $W$ and $\psi_1$
terms of $c_1$ come with $\frac{1}{4\epsilon}-\frac{79}{60}$ and $\frac{1}{4\epsilon}-\frac54$ in place of $\frac{1}{4\epsilon}$. The constants come from the $O(\epsilon)$ parts of $\mathcal{N}_d$ and of the prefactors. In three dimensions with a cutoff, by contrast, the two terms merge into $\rho_3\,r^3$. This term gives only
$\rho_3\ln r_0$, which is all that is needed to determine $f_{4l}$.

\subsubsection{\texorpdfstring{$\langle[1/r^4]_\epsilon\rangle$}{<[1/r4]>}}
The same procedure works for $[1/r^4]_\epsilon\equiv\big(\vec\nabla[1/r]_\epsilon\big)^2 = C_\epsilon^2(d-2)^2\,r^{2-2d}$. Here the pole comes from the first-order
term of the density, $r^{1+2\epsilon}$, with a single Coulomb insertion. With $[(4\pi)^\epsilon\Gamma(1+\epsilon)]^2$ pulled out and the $\gamma_E$ of Eq.~(\ref{r4def}) included, it gives
$2\mu e_ae_b\langle4\pi\delta^d(r)\rangle\big[\frac{1}{4\epsilon}-1\big]$, which is Eq.~(\ref{r4eps}), needed for $f_3$. For two
electrons, it agrees with Eq.~(3.17) of Ref.~\cite{Pachucki2006}.

% =====================================================================================================
\section{Pachucki--Komasa parametrization}\label{sec:texp}
% =====================================================================================================
Pachucki and Komasa~\cite{PachuckiKomasa2003,PachuckiKomasa2004} use the variable $t=1/\sqrt{1+2k}$, in which Eq.~(\ref{lnk0int}) becomes
\begin{align}
	{\cal D}\,\ln k_0 = \int_0^1 \frac{{\rm d}t}{t^3}\,\Big[\hat f(t) - \hat f_0 - \hat f_2\,t^2\Big], \qquad \hat f(t) \equiv f\big(k(t)\big).
	\label{lnk0t}
\end{align}
In Refs.~\cite{PachuckiKomasa2003,Puchalski2019,Silkowski2023}, the function $\hat f(t)$ is called $f(t)$, and we add the hat to
distinguish it from $f(k)$. Rewriting Eq.~(\ref{fkexp}) in this variable, with the coefficient labels used for H$_2$ in Ref.~\cite{Silkowski2023}, we find
\begin{align}
	\hat f(t) ={}& \hat f_0 + \hat f_2\,t^2 + \hat f_3\,t^3 + \big(\hat f^l_4\ln t + \hat f_4\big)\,t^4 \nonumber\\
	&+ \hat f_5\,t^5 + \big(\hat f^l_6\ln t + \hat f_6\big)\,t^6 + \hat f_7\,t^7 + O(t^8\ln t),
	\label{ftexpt}
\end{align}
with
\begin{align}
	\hat f_0 &= f_1, \quad \hat f_2 = 2f_2, \quad \hat f_3 = 2\sqrt2\,f_{5/2}, \quad \hat f^l_4 = -8f_{3l}, \nonumber\\*
	\hat f_4 &= 2f_2 + 4f_3 - 4\ln2\,f_{3l}, \quad \hat f_5 = \sqrt2\,\big(3f_{5/2}+4f_{7/2}\big), \nonumber\\
	\hat f^l_6 &= -16\,(f_{3l}+f_{4l}), \nonumber\\
	\hat f_6 &= 2f_2 + 8f_3 - 4f_{3l} + 8f_4 - 8\ln2\,(f_{3l}+f_{4l}), \nonumber\\
	\hat f_7 &= \sqrt2\,\Big(\frac{15}{4}\,f_{5/2} + 10\,f_{7/2} + 8\,f_{9/2}\Big).
\end{align}
This fixes $\hat f(t)$ through the term $t^7$, and hence the integrand of Eq.~(\ref{lnk0t}) through the term $t^4$.

% =====================================================================================================
\section{Vacuum integrals}\label{sec:masters}
% =====================================================================================================
Throughout, each loop comes with the measure $\int\frac{{\rm d}^dq}{(2\pi)^d}$, the propagators are Euclidean, and $m=\sqrt{2\mu_{ab}k}$.
The basic one-loop integrals are~\cite{Smirnov2012}
\begin{align}
	T(\lambda_1,\lambda_2) &\equiv \int\frac{{\rm d}^dq}{(2\pi)^d}\,\frac{1}{(q^2+m^2)^{\lambda_1}\,(q^2)^{\lambda_2}} \nonumber\\
	&= \frac{(m^2)^{d/2-\lambda_1-\lambda_2}}{(4\pi)^{d/2}}\,\frac{\Gamma(\frac d2-\lambda_2)\,\Gamma(\lambda_1+\lambda_2-\frac d2)}{\Gamma(\frac d2)\,\Gamma(\lambda_1)}, \\
	\int\frac{{\rm d}^dq}{(2\pi)^d}\,&\frac{1}{(q^2)^{\lambda_1}\,[(\vec p-\vec q)^2]^{\lambda_2}} = \frac{G(\lambda_1,\lambda_2)\,(p^2)^{d/2-\lambda_1-\lambda_2}}{(4\pi)^{d/2}},
\end{align}
with
\begin{align}
	G(\lambda_1,\lambda_2) \equiv \frac{\Gamma(\frac d2-\lambda_1)\,\Gamma(\frac d2-\lambda_2)\,\Gamma(\lambda_1+\lambda_2-\frac d2)}{\Gamma(\lambda_1)\,\Gamma(\lambda_2)\,\Gamma(d-\lambda_1-\lambda_2)},
\end{align}
which Ref.~\cite{Smirnov2012} writes for $d=4-2\epsilon$. The two-loop sunsets
\begin{align}
	&I(\lambda_1,\lambda_2,\lambda_3,m_2,m_3) \nonumber\\
	&\equiv \int\!\!\int \frac{1}{[p_1^2]^{\lambda_1}\,[(\vec p_1-\vec p_2)^2+m_2^2]^{\lambda_2}\,[p_2^2+m_3^2]^{\lambda_3}}
\end{align}
are needed only for $m_2=m_3=m$ and for $m_2=0$, $m_3=m$ (see Appendix~\ref{sec:massscales}). In the first case~\cite{DavydychevTausk1993},
\begin{align}
	&I(\lambda_1,\lambda_2,\lambda_3,m,m) = \frac{(m^2)^{d-\Lambda}}{(4\pi)^d} \nonumber\\
	&\quad\times\frac{\Gamma(\frac{d}{2}-\lambda_1)\,\Gamma(\lambda_{12} - \frac{d}{2})\,\Gamma(\lambda_{13}-\frac{d}{2})\,\Gamma(\Lambda-d)}{\Gamma(\Lambda+\lambda_1-d)\,\Gamma(\lambda_2)\,\Gamma(\lambda_3)\,\Gamma(\frac{d}{2})},
\end{align}
with $\lambda_{ij}\equiv\lambda_i+\lambda_j$ and $\Lambda\equiv\lambda_1+\lambda_2+\lambda_3$. In the second case, the lines with $\lambda_1$ and $\lambda_2$ are massless, and
integrating out this one-loop subdiagram gives
\begin{align}
	I(\lambda_1,\lambda_2,\lambda_3,0,m) = \frac{G(\lambda_1,\lambda_2)}{(4\pi)^{d/2}}\,T\big(\lambda_3,\lambda_{12}-\tfrac d2\big).
\end{align}
For example, with the factor $[(4\pi)^\epsilon\Gamma(1+\epsilon)]^2$ pulled out,
\begin{align}
	I(1,1,1,0,m) &= \frac{1}{64\pi^2} \Big[ \frac{1}{\epsilon} + 2 - 4\ln m \Big] + O(\epsilon), \nonumber\\
	I(1,1,1,m,m) &= \frac{1}{64\pi^2} \Big[ \frac{1}{\epsilon} + 2 - 4\ln m - 4\ln 2 \Big] + O(\epsilon).
	\label{sunsetEps}
\end{align}
The master integrals of Fig.~\ref{fig:mi12loop} are the tadpole $J=T(1,0)$, its square $J^2$, and the sunset $K_1\equiv I(1,1,1,0,m)$ with one massive line.
The sunset with two massive lines reduces to $J^2$, $I(1,1,1,m,m)=(d-2)\,J^2/[2(3-d)\,m^2]$.

The three-loop master integrals $J^3$, $JK_1$, $I_1$, $I_2$, and $G_1$ of Fig.~\ref{fig:mi3loop} enter $f_{7/2}$ and $f_{9/2}$, and the four-loop ones of
Fig.~\ref{fig:mi4loop} enter $f_4$.
At three and four loops, we also need the sunset with two massive lines and a massless line of arbitrary index,
$S(\lambda_1,\lambda_2,\lambda_3) \equiv I(\lambda_3,\lambda_1,\lambda_2,m,m)$. As for $K_1$, the key step is to integrate out the
massless subdiagrams first. Each of them gives a power of the momentum flowing through it. After this step, all master integrals of
Figs.~\ref{fig:mi3loop} and~\ref{fig:mi4loop} except $GG_2$ become products of $\Gamma$ functions,
\begin{align}
	I_1 &= \frac{G(1,1)\,G(2-\frac d2,1)}{(4\pi)^{d}}\,T(1,3-d), \nonumber\\
	I_2 &= \frac{G(1,1)}{(4\pi)^{d/2}}\,S\big(1,1,2-\tfrac d2\big), \nonumber\\
	G_1 &= \frac{G(1,1)^2}{(4\pi)^{d}}\,T(1,4-d), \nonumber\\
	BB_1 &= \frac{G(1,1)\,G(2-\frac d2,1)\,G(3-d,1)}{(4\pi)^{3d/2}}\,T\big(1,4-\tfrac{3d}{2}\big), \nonumber\\
	BB_2 &= \frac{G(1,1)\,G(2-\frac d2,1)}{(4\pi)^{d}}\,S(1,1,3-d), \nonumber\\
	GG_1 &= \frac{G(1,1)^2\,G(1,2-\frac d2)}{(4\pi)^{3d/2}}\,T\big(1,5-\tfrac{3d}{2}\big).
\end{align}
$GG_2$ is the only exception. Here the massless subdiagrams leave a two-loop sunset with two massive lines, one of which carries an extra
factor $(q^2)^{d/2-2}$. We write it as a one-fold Mellin--Barnes integral~\cite{BoosDavydychev1991,DavydychevTausk1993,Smirnov2012} and close
the contour on the right, which gives
\begin{align}
	GG_2 &= \frac{G(1,1)^2\,\Gamma(d-2)\,(m^2)^{2d-6}}{(4\pi)^{2d}\,\Gamma(2-\frac d2)\,\Gamma(\frac d2)}\,\big(A\,F + B\big), \nonumber\\
	F &\equiv {}_3F_2\Big(5-\tfrac{3d}{2},\,6-2d,\,1;\,4-d,\,3-\tfrac d2;\,1\Big), \nonumber\\
	A &\equiv \frac{\Gamma(d-3)\,\Gamma(5-\frac{3d}{2})\,\Gamma(6-2d)}{\Gamma(3-\frac d2)}, \nonumber\\
	B &\equiv \frac{\Gamma(3-d)^2\,\Gamma(2-\frac d2)\,\Gamma(2d-5)}{\Gamma(\frac{3d}{2}-3)}.
	\label{gg2closed}
\end{align}

Schr\"oder and Vuorinen~\cite{SchroderVuorinen2005} tabulated all single-scale vacuum master integrals up to three loops, and the
four-loop ones with an even number of massive lines at each vertex, normalized to powers of the one-loop tadpole $J$.
In their classification, $BB_{1,2}$ belong to the four-loop topology BB and $GG_{1,2}$ to the topology G, while our $I_{1,2}$ and $G_1$
have the three-loop topologies with four and five lines, respectively. After division by the appropriate power of $J$, our $K_1$, $I_1$,
$I_2$, $G_1$, and $BB_2$ agree with their Eqs.~(6.6), (6.10), (6.11), (6.22), and (6.35). The other four-loop masters, $BB_1$, $GG_1$,
and $GG_2$, have vertices with a single massive line and are therefore not in Ref.~\cite{SchroderVuorinen2005}.

% =====================================================================================================
\section{Mass scales of the hard-scale integrals and the double-hard region}\label{sec:massscales}
% =====================================================================================================
In the hard region of a single pair $(a,b)$, every insertion acts only on the relative momentum $\vec p_{ab}$, and the expansion
of the resolvent in Eq.~(\ref{resexp}) produces only the propagators $2\mu_{ab}/(p_{ab}^2+m^2)$ with the single scale $m=\sqrt{2\mu_{ab}k}$.
A second scale requires two relative momenta to be hard at the same time, which by the power counting of Sec.~\ref{sec:powercounting}
happens first at the order $k^{-9/2}$. In general, such double-hard integrals do not factorize into single-scale ones.

At the order $k^{-9/2}$, the double-hard region of three particles enters through the chains of Eq.~(\ref{f92DHch}), which have one vertex
on each of the pairs $(a,b)$, $(a,c)$, and $(b,c)$. A vertex of the pair $(i,j)$ transfers a momentum $\vec q_{ij}$ to particle $i$ and $-\vec q_{ij}$
to particle $j$. Each of the three particles has to give back the momentum it has received, which requires $\vec q_{ac}=-\vec q_{ab}$ and
$\vec q_{bc}=\vec q_{ab}$, so only one loop momentum $\vec q\equiv\vec q_{ac}$ is left. Between two vertices, the particles therefore carry the momenta $\pm\vec q$
of a single pair, and each propagator is that of this pair, with the kinetic energy $q^2/2\mu_{ij}$.
With $V_{ab}$ in the hard tail of the bra, $x=(a,c)$, and $y=(b,c)$, for example, the vertices of Eq.~(\ref{vertices}) give
\begin{align}
	&\big\langle\psi_{00}\big|V_{ab}\,G_0\,\vO_{ac}\,G_k\,\vO_{bc}\big|\psi_{00}\big\rangle \nonumber\\
	&= |\psi_{00}|^2\int\frac{{\rm d}^dq}{(2\pi)^d}\,\frac{4\pi e_ae_b}{q^2}\,\frac{-2\mu_{ab}}{q^2}\,\frac{-4\pi i\beta_{ac}\,q^i}{q^2} \nonumber\\
	&\quad\times\frac{2\mu_{bc}}{q^2+m_{bc}^2}\,\frac{4\pi i\beta_{bc}\,q^i}{q^2} \nonumber\\
	&= -4\,(4\pi)^3\beta_{ac}\beta_{bc}\,e_ae_b\,|\psi_{00}|^2\int\frac{{\rm d}^dq}{(2\pi)^d}\,\frac{\mu_{ab}\,\mu_{bc}}{q^6\,(q^2+m_{bc}^2)},
	\label{DHchain}
\end{align}
with $m_{bc}^2=2\mu_{bc}k$. Here $G_k$ is the propagator of the pair $y$ and $G_0$ that of $z$, whereas the chain with $V_{ab}$ in the resolvent contains
the propagators $G_k$ of both pairs $x$ and $y$. For the Coulomb exchange on $z=(a,b)$, each chain with $V_{ab}$ in the hard tail of the bra equals its mirror image with $V_{ab}$ in the hard tail
of the ket, and the two orderings of $x$ and $y$ in the resolvent chain are equal. Equation~(\ref{DHchain}) and its mirror image thus give the first term below. Placing $V_{ab}$ in the hard tail of the bra, in the resolvent, and in the hard tail of the ket, we find that the six chains add up to
\begin{align}
	&-8\,(4\pi)^3\beta_{ac}\beta_{bc}\,e_ae_b\,|\psi_{00}|^2\int\frac{{\rm d}^dq}{(2\pi)^d}\bigg[\frac{\mu_{ab}\,\mu_{bc}}{q^6\,(q^2+m_{bc}^2)} \nonumber\\
	&\quad+ \frac{\mu_{ac}\,\mu_{bc}}{q^4\,(q^2+m_{ac}^2)(q^2+m_{bc}^2)} + \frac{\mu_{ab}\,\mu_{ac}}{q^6\,(q^2+m_{ac}^2)}\bigg],
	\label{DHint}
\end{align}
with $m_{ij}^2=2\mu_{ij}k$. The first and last terms are the tadpoles $T(1,3)$ of Appendix~\ref{sec:masters} with the masses $m_{bc}$ and $m_{ac}$.
After partial fractioning, the middle term becomes the difference of the tadpoles $T(1,2)$ with these two masses, divided by $m_{bc}^2-m_{ac}^2$.
Taken literally in three dimensions, the radial integral of each chain would have an infrared power divergence at $q\to0$. In dimensional
regularization, however, each chain is finite, since $T(1,3)=1/(4\pi m^5)$ and $T(1,2)=-1/(4\pi m^3)$ at $d=3$. Multiplied by $k^{5/2}$ and
integrated over the remaining coordinates, Eq.~(\ref{DHint}) gives Eq.~(\ref{f92DHT}). The Supplemental Material~\cite{SM} evaluates all 18 chains of Eq.~(\ref{f92DHch}) for arbitrary masses.
In the BO limit, with electrons $a$ and $b$ and a nucleus $c$, only $\eta_c=-Z_c^2/4$ survives, which gives $Z_c^2/\sqrt2$ for each pair of electrons.
Two disjoint pairs do not contribute at this order, because they need at least four vertices to form a closed loop of momentum transfers.

% =====================================================================================================
\section{Relation to the notation of Forrey and Hill}\label{sec:FH}
% =====================================================================================================
Forrey and Hill~\cite{ForreyHill1993} consider $N$ electrons of unit mass and charge $-1$ and $K$ infinitely heavy nuclei
with charges $Z_k$ at positions $\vec R_k$. Their electron index $j$ and nucleus index $k$ correspond to our pair $(a,X)$, with
$Z_k=Z_X=\beta_{aX}=-e_ae_X$ and $\mu_{aX}=1$. Their state $\psi_n$ with the energy $E_n$ is our $\Psi$ with $E$, and their total electron
momentum is $\vec P=\sum_j\vec p_j=-\vec J$. They expand the function $f_2(W)$ of their Eq.~(3.6) in the photon energy, which they
call $W$ (not to be confused with our operator $W$). This function is $\ft(k)/k$ without the contribution of the states below $\Psi$.
That contribution is of the order $k^{-2}$ and has no half-integer powers, so the coefficients of their Eq.~(3.1) are
\begin{align}
	&C_1 = f_{5/2}, \qquad C_2 = f_{3l}, \qquad C_4 = f_{7/2}, \nonumber\\
	&C_3 = f_3 - \sum_{m<n}|\langle\psi_m|\vec J|\psi_n\rangle|^2(E_m-E_n)^2.
	\label{FHC}
\end{align}
Their $C_1$ and $C_2$ [Eqs.~(3.2) and (3.3)] coincide with our $f_{5/2}$ and $f_{3l}$ of Eq.~(\ref{res52}). Their $C_3$ [Eq.~(3.4)] contains
$1/r_{aX}^4$ regularized with a unit cutoff. Using, as they do, the cusp condition $\rho_1=-2Z_X\rho_0$, and identifying their $\gamma$ with $\gamma_E$,
this matrix element equals $\langle1/r^4\rangle+4\pi\rho_0(1+2Z_X\gamma_E)$, with $\langle1/r^4\rangle$ of Eq.~(\ref{r4def}). With this relation,
their $C_3$ reproduces Eq.~(\ref{FHC}) with $f_3$ of Eq.~(\ref{res3}). Their Eq.~(3.5) reads
\begin{align}
	&C_4 = 2\pi\sqrt2\sum_{j,k}Z_k^2\bigg\{\Big[E_n+\Big(1-\frac{\pi^2}{3}\Big)Z_k^2\Big]\rho_0 \nonumber\\*
	&\quad- \Big\langle\psi_n\Big|\,\delta(\vec r_j-\vec R_k)\Big(V+\frac{Z_k}{|\vec r_j-\vec R_k|}+T-\frac12\,p_j^2\Big)\Big|\psi_n\Big\rangle \nonumber\\*
	&\quad- \frac{1}{4\pi}\bigg[\frac{\partial^2\rho^{(j,k,k)}_{0,0;0,0;n}(r,r)}{\partial r^2}\bigg]_{r=0} \!\!\!\! - \frac{3}{4\pi}\sum_{m=-1}^{1}\rho^{(j,k,k)}_{1,m;1,m;n}(0,0)\bigg\},
	\label{FHC4}
\end{align}
where $\rho^{(j,k,k)}_{l,m;l,m;n}(r,r)=r^{-2l}\int{\rm d}\tau\,|f^{(j,k)}_{l,m,n}(r)|^2$ is the density projected onto the partial wave $(l,m)$
of $\vec r_j-\vec R_k$, with $f^{(j,k)}_{l,m,n}(r)=\int{\rm d}\Omega\,Y^*_{l,m}(\Omega)\,\psi_n$, and $\tau$ denotes the remaining coordinates
[their Eqs.~(3.29) and (3.30)]. In the BO limit, Eq.~(\ref{Wdef}) gives $W_{aX}=T-\frac12p_a^2+V+Z_X/r_{aX}-E$, and the first two terms
of Eq.~(\ref{FHC4}) combine into $(1-\frac{\pi^2}{3})Z_X^2\rho_0-\langle\delta^3(r_{aX})\,W_{aX}\rangle$. The other two terms follow from the
expansion of Appendix~\ref{sec:cusp}. The $S$-wave term, with the derivative acting on the diagonal $\rho(r,r)$, is
$2\rho_2^{(S)}=\frac{10}{3}Z_X^2\rho_0+\frac43\langle\delta^3(r_{aX})\,W_{aX}\rangle$, and the $P$-wave term is
$\int{\rm d}\tau\,\psi_1^{i*}\psi_1^i=\langle\vec p_a\,\delta^3(r_{aX})\,\vec p_a\rangle$. Altogether,
\begin{multline}
	C_4 = -\tfrac{1}{\sqrt2}\sum_{a,X}Z_X^2\Big[\tfrac{7+\pi^2}{3}Z_X^2\big\langle4\pi\delta^3(r_{aX})\big\rangle \\
	+ \tfrac73\big\langle4\pi\delta^3(r_{aX})\,W_{aX}\big\rangle + \big\langle\vec p_a\,4\pi\delta^3(r_{aX})\,\vec p_a\big\rangle\Big],
\end{multline}
which is our Eq.~(\ref{res72BO}). Its three terms correspond one to one to the three structures of Sec.~\ref{sec:powercounting}.
Two Coulomb exchanges give $-\frac{7+\pi^2}{3}$, one insertion of $W_{aX}$ gives $-1-\frac43$, and the gradient term gives $-1$.

\bibliography{bethelog_asymp}

\end{document}